\documentclass[sigconf,nonacm]{acmart}

\usepackage{tikz}
\usetikzlibrary{arrows.meta, positioning, shapes.misc}
\ifdefined\iflatexml
  \DeclareRobustCommand{\icon}[1]{\textbf{(#1)}}
\else
\makeatletter
\@namedef{icon@map@A}{icon_cap_a}
\@namedef{icon@map@B}{icon_cap_b}
\@namedef{icon@map@C}{icon_cap_c}
\DeclareRobustCommand{\icon}[1]{%
  \raisebox{-0.4ex}{\includegraphics[height=1.0em]{fig/icons/\@ifundefined{icon@map@#1}{icon#1}{\@nameuse{icon@map@#1}}.png}}%
}
\makeatother
\fi
\usepackage{framed}
\usepackage{xcolor}
\usepackage{xspace}
\usepackage{enumitem}
\usepackage{algorithm}
\usepackage{algpseudocode}
\usepackage{tabularx}
\usepackage{pifont}

\newcommand{\sys}{ExpoComic\xspace}
\definecolor{framecolor}{rgb}{0.8,0.2,0.2} 
 {\endMakeFramed}

\newcommand{\red}[1]{#1}
\newcommand{\revise}[1]{#1}

\AtBeginDocument{%
  }

\usepackage{listings}
\begin{document}

\title[\sys]{\sys: Generating Interactive and Content-Faithful Comics
from Expository Texts}

\author{Sizhe Cheng}
\affiliation{%
  \department{College of Computing and Data Science}
  \institution{Nanyang Technological University}
  \city{Singapore}
  \country{Singapore}
}
\email{sizhe003@e.ntu.edu.sg}

\author{Black Sun}
\affiliation{%
  \department{Department of Computer Science}
  \institution{Aarhus University}
  \city{Aarhus}
  \country{Denmark}
}
\email{black.sun.hci@gmail.com}

\author{Fengyan Lin}
\affiliation{%
  \department{Department of Computer Science and Engineering}
  \institution{Hong Kong University of Science and Technology}
  \city{Hong Kong}
  \state{Hong Kong}
  \country{China}
}
\email{fengyan.lin@connect.ust.hk}

\author{Zhilan Zhou}
\affiliation{%
  \department{National Institute of Education}
  \institution{Nanyang Technological University}
  \city{Singapore}
  \country{Singapore}
}
\email{zhilan.zhou@nie.edu.sg}

\author{Yong Wang}
\authornote{Corresponding author.}
\affiliation{%
  \department{College of Computing and Data Science}
  \institution{Nanyang Technological University}
  \city{Singapore}
  \country{Singapore}
}
\email{yong-wang@ntu.edu.sg}

\renewcommand{\shortauthors}{Cheng et al.}

\begin{abstract}

Expository texts, such as manuals and agreements, are often difficult to comprehend due to complex concepts and procedures. While transforming them into comics reduces cognitive load, current generative AI outputs often suffer from misleading metaphors and misaligned information. To address this, we formalize a design space that decouples what to explain from how to explain it, and present \sys, a browser extension using a multi-agent approach to generate coherent, faithful explanatory comics. \sys also preserves semantic links, enabling readers to trace visual elements back to the original sentences and request on-demand explanations. An expert evaluation shows that \sys outperforms a direct-generation baseline in structural coherence and metaphor quality. \revise{A user study with 16 participants shows that \sys's reading interface reduces workload on five of the six NASA-TLX subscales and improves quiz scores compared to a text-and-chat baseline.}

\end{abstract}

\ccsdesc[500]{Human-centered computing~Human computer interaction (HCI)}
\ccsdesc[500]{Human-centered computing~Interactive systems and tools}

\keywords{Generative AI, Visual Narratives, Image Generation, Interactive System}

\begin{teaserfigure}
  \centering
  \includegraphics[width=0.9\textwidth]{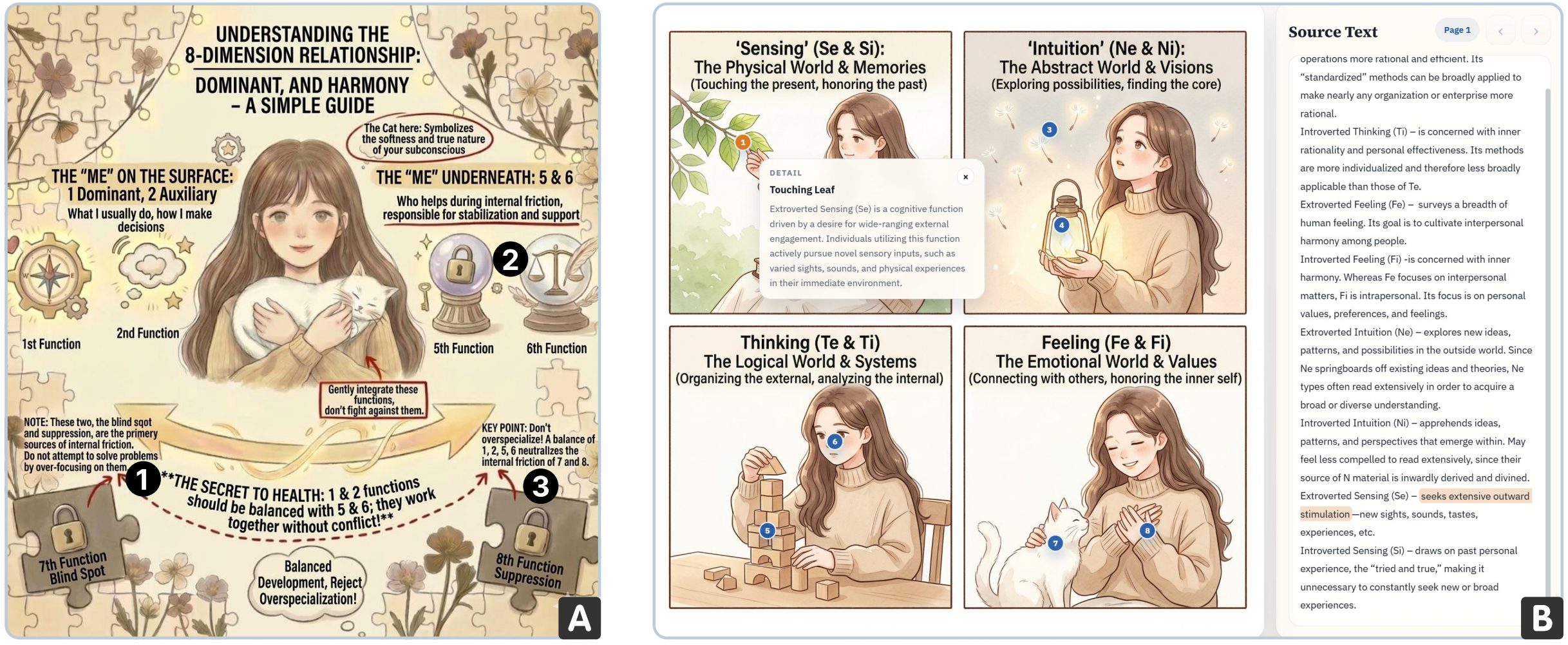}
  \Description{Two images side by side. Left (A): a single AI-generated explanatory poster about eight cognitive functions, crowded with text boxes and mixed symbols such as locks, a cat, a compass, and scales; three numbered markers point to its problems. Right (B): an \sys page with four comic panels in which the same girl appears in scenes for Sensing, Intuition, Thinking, and Feeling; numbered hotspots sit on objects, one hotspot has an open detail card, and a Source Text panel on the right shows a highlighted sentence.}
  \caption{A comparison of a typical AI-generated explanatory figure~\icon{A}\protect\footnotemark[1] and a comic generated by \sys~\icon{B}, both explaining the cognitive function theory. \icon{A} a traditional AI explanatory figure suffers from critical issues: \icon{x1} cluttered text-heavy annotations overwhelm the visual channel (Imbalanced Modality Allocation), \icon{x2} inconsistent metaphorical imagery such as locks, cats, and books lack a unified conceptual mapping (Metaphor Drift), and \icon{x3} the relationships among the eight cognitive functions are difficult to trace (Broken Causal Logic). \icon{B} \sys resolves these via two mechanisms. Left: Comic panels maintain a Systemic \& Consistent Metaphor with coherent scenes per cognitive axis, plus interactive markers revealing detailed explanations on click. Right: The Source Text panel provides Traceable Provenance, linking visuals to the original text for factual fidelity and verifiability.}
  \label{fig:teaser}
\end{teaserfigure}

\maketitle
{\renewcommand{\thefootnote}{\fnsymbol{footnote}}\footnotetext[1]{\revise{Image A was generated by the authors using AI with a descriptive prompt to imitate the style of an explanatory figure on RedNote.}}}
\section{Introduction}

Expository texts are a type of nonfiction text whose core purpose is to describe, explain, and convey information~\cite{slater1989research}. Such materials, like product manuals and software agreements, are essential for conveying complex concepts, but they are often difficult to follow, presenting dense abstractions, unfamiliar terminology, and multi-step causal chains that exceed readers’ working memory~\revise{\cite{mayer2005cognitive}}. As a result, readers may disengage before reaching key insights. Visual explanations offer an alternative by externalizing structure and guiding attention through narrative sequences. Among them, comics are particularly effective, as they leverage sequential storytelling, controlled pacing, and knowledge metaphors to enhance comprehension~\cite{mayer2002multimedia, hosler2011comic}. Traditionally, transforming explanatory text into clear, compelling comics is expensive. This process requires a multidisciplinary skill set, demanding that creators possess deep domain understanding, narrative organization skills, and artistic illustration capabilities~\cite{singhcomix, codetoon}. Therefore, due to the inefficiencies of manual creation, most explanatory texts still lack accompanying comics and rely instead on simple, static illustrations.

While the rapid advancement of generative AI has begun to bridge this gap, current AI-generated comics often rely on monolithic text-to-image workflows, resulting in outputs that are random, ephemeral, and structurally disjointed~\cite{chen2024collaborative}. To understand these limitations, we conducted a formative study analyzing user experiences and a corpus of AI-generated comics. Our analysis revealed systematic failures in cognitive translation, including misleading metaphors and misaligned information granularity.

These findings suggest that generating effective explanatory comics cannot be treated as a simple text-to-image task. Instead, it requires principled decisions across multiple dimensions that decouple \textbf{what} to explain from \textbf{how} to explain it. 
Combining these findings with instructional design theory~\cite{plass2014emotional, mayer2005cognitive}, we formalize this into a design space for generating explanatory comics, comprising four primary dimensions: visual style and persona, structural logical extraction, metaphorical mapping, and cognitive chunking. This design space maps logical relations (definitional, sequential, and causal) to visual and interaction strategies, guiding structured text-to-comic generation.

To instantiate this design space, we developed \sys: a system that transforms expository text into interactive comics. \sys operates through a structured, multi-agent generation pipeline. Once the user specifies the text and selects a visual style, the system's agents execute three key phases: (i) extracting and organizing key information and logical relationships from the source text, (ii) translating them into panel-level scripts through controlled dramatization and pacing, and (iii) generating cohesive visuals that adhere to the structural constraints specified in our design space.
Crucially, \sys leverages the explicitly traceable structures generated during this pipeline to enable semantic interactive reading. Unlike conventional generative tools that produce static, ``take-it-or-leave-it'' images, \sys continuously links the visual narrative back to the source text. Users can interact with specific panels or visual elements to access on-demand local explanations, query abstract concepts, and inspect the original source material.
Through an expert evaluation of the generated comics and a user study involving 16 participants, we demonstrate that \sys improves structural coherence and logical accuracy\revise{, and that \sys's reading interface lowers perceived workload and improves quiz performance compared to a text-and-chat baseline}. 

In summary, this paper makes the following contributions:
\begin{itemize}[leftmargin=*]

\item \textbf{Empirical Insights and Design Space:} We conduct a formative study that identifies a gap in current generative workflows and synthesize its findings into a novel design space for generating explanatory comics.

\item \textbf{System and Interaction Design:} We propose \sys, a novel system that integrates a structured pipeline for generating comics from complex text with an interactive reading interface.

\item \textbf{Evaluation:} We perform a mixed-method evaluation and fidelity audit to assess our design space against direct generation and \sys's reading interface against a text-and-chat baseline.

\end{itemize}

\section{Related Work}

This section reviews related work across three primary domains: creating educational comics as explanatory media, generating comics with AI, and designing interactive reading interfaces.

\subsection{Explanatory Comics}

Educational comics combine text with sequential images to distribute complex explanations across panels, supporting reader-paced segmentation and multimodal integration~\cite{mayer2002multimedia, 9552591}. 
Prior work shows that narrative organization in comics influences comprehension and learning outcomes~\cite{cohn2014architecture, cohn2020visual, 10.1145/3290605.3300483}, with benefits particularly pronounced for learners with limited prior knowledge~\cite{hosler2011comic, topkaya2023meta, suh2020coding}. In data communication, data comics further demonstrate how sequential art can support explanatory storytelling by integrating text and visualization~\cite{schroder2023telling, bach2017emerging,10.1145/3290605.3300335}. In education, recent tools such as comic construction kits~\cite{boucher2024comic} and semi-automatic authoring tools~\cite{kim2024dg} provide scaffolding for creating such narratives, helping students learn and explain visualization techniques. \revise{Computational notebook extensions like ToonNote~\cite{10.1145/3411764.3445434} provide structured scaffolding that converts analytical outputs into interactive data comics. 
Translating abstract expository logic into accurate visuals requires preserving the relational structure between source concepts and visual representations, which is formalized by structure-mapping theory~\cite{gentner1983structure} and operationalized in computational visual metaphor systems like VisiBlends~\cite{chilton2019visiblends}. This preservation is particularly critical in domains like legal information, where visual explanations must encode obligations, conditions, and dependencies without obscuring the underlying clauses~\cite{passera2017diagrams, onami2025legalviz}. }However, most of this work evaluates comprehensibility, engagement, and readability; whether readers’ interpretations match the source is rarely measured or made checkable~\cite{mayer2002multimedia, cohn2014architecture, cohn2020visual, suh2020coding, bach2017emerging}. 
This gap motivates a more principled design perspective that treats explanatory comics as a structured representation problem.

\subsection{Generating Comics with AI}

\begin{figure*}[t]
\centering
\includegraphics[width=\textwidth]{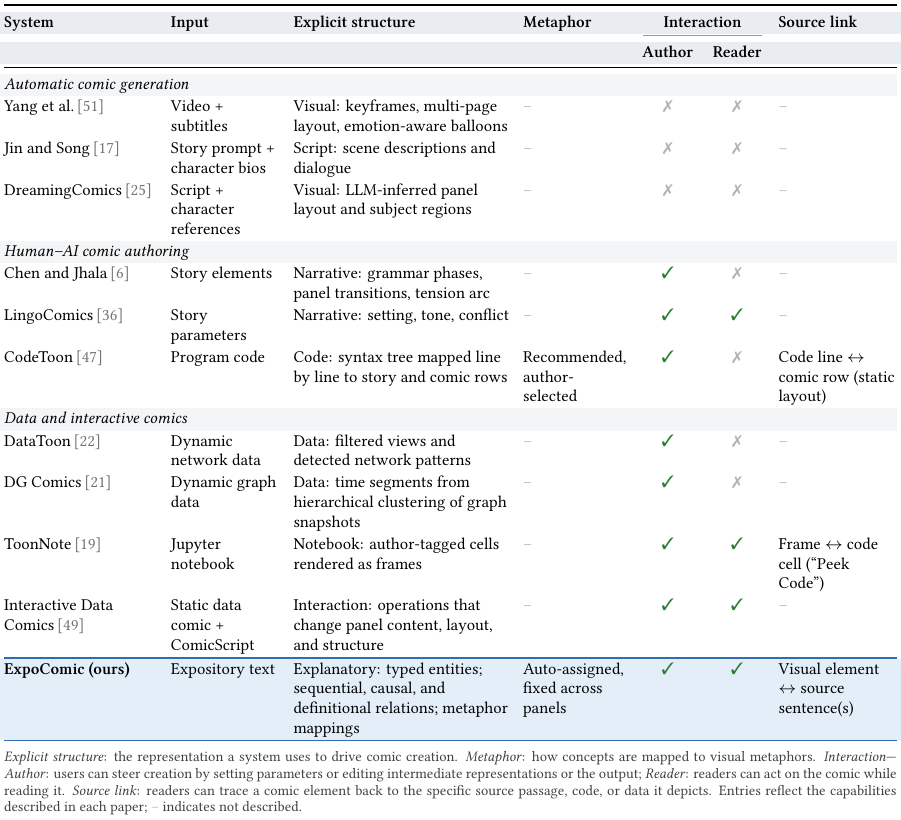}
\Description{A comparison table rendered as a figure. Rows list prior systems in three groups, each with its input, the explicit structure that drives comic creation, how it maps concepts to metaphors, whether authors and readers can interact, and whether readers can trace a comic element to its source. Automatic comic generation: Yang et al. (video and subtitles; visual structure of keyframes and layouts), Jin and Song (story prompt; script), and DreamingComics (script; LLM-inferred layout); none supports author or reader interaction or source links. Human-AI comic authoring: Chen and Jhala (narrative grammar phases), LingoComics (story parameters; author and reader interaction), and CodeToon (syntax tree mapped to comic rows; author-selected metaphors; links code lines to comic rows). Data and interactive comics: DataToon, DG Comics, ToonNote (links frames to code cells), and Interactive Data Comics; all support author interaction. The last row, \sys, takes expository text, uses an explanatory structure of typed entities, relations, and metaphor mappings, assigns metaphors automatically and keeps them fixed, supports both author and reader interaction, and links each visual element to its source sentences.}
\caption{\revise{A comparison of \sys with prior comic generation and authoring systems.}}
\label{fig:comparison}
\end{figure*}

\revise{Automatic comic generation has advanced rapidly with LLMs and diffusion models~\cite{chen2024collaborative, jin2023generating}. Current automatic comic generation pipelines either stylize existing media~\cite{yang2021automatic} or generate comics directly from text, with an LLM writing the script and a diffusion model rendering the panels~\cite{jin2023generating, kwon2025dreamingcomics}; yet their explicit structure serves spatial layout and character consistency rather than the underlying content. Interactive systems add human control through comic-authoring idioms~\cite{chen2024collaborative}, story parameters~\cite{panchalLingoComicsCoAuthoringComic2024}, or a program's structure mapped onto panels~\cite{codetoon}, but they rely on narrative or already formalized structures (e.g., code) rather than the explanatory structure of a phenomenon (its entities, mechanisms, and causal dependencies). This gap matters because generated comics often lose sequential logic~\cite{onal2025comparing}, and users struggle to turn abstract concepts into visual prompts~\cite{guo2025prompt}. Extending CodeToon's structure mapping from code to free-form explanations, we build an explicit explanatory backbone for comic generation (Figure~\ref{fig:comparison}).}

\newcolumntype{L}[1]{>{\raggedright\arraybackslash}p{#1}}
\newcolumntype{Y}{>{\raggedright\arraybackslash}X}

\subsection{Interactive Reading Interfaces}

A growing body of HCI research focuses on interactive reading interfaces that augment static documents with contextual, multimodal support~\cite{10.1145/2858036.2858387, 10.1145/3173574.3173612, 10.1145/3290605.3300483}. Systems such as ScholarPhi~\cite{head2021augmenting} and the Semantic Reader~\cite{lo2024semantic} enhance scholarly reading by providing localized definitions, structured navigation, and dynamic content overlays, while Threddy helps researchers extract, organize, and revisit research threads with supporting evidence~\cite{kang2022threddy}. Other approaches integrate multimedia elements, such as embedded videos, interactive notes, or animated figures, to support comprehension and reduce cognitive load~\cite{Kim2023PapeosARA, Zhao2025NoteItASA, grossman2015your, zhang2022storybuddy}. These systems are often grounded in dual coding theory, leveraging complementary verbal and visual representations to reinforce understanding~\cite{paivio1990mental}.
However, these approaches predominantly focus on content consumption. By applying interactivity post-hoc to already-constructed materials, they improve access and interpretation but do not shape how explanations are generated. Instead, our approach builds interaction directly into the generation pipeline, leveraging it as a core mechanism to structure and guide the creation of explanatory comics.

\vspace{-2mm}
\section{Formative Study}
To empirically understand the limitations of current AI-generated explanatory comics, we conducted a formative study examining how current AI workflows translate complex expository text and how readers perceive them. \revise{The formative study was approved by our university's IRB.}
\vspace{-2mm}

\subsection{Methodology}
Our study consisted of two phases: an artifact analysis of user-elicited comics and in-depth reading sessions. First, to ground our research in real-world practices, we crowdsourced a corpus of 30 AI-generated explanatory comics from popular social media platforms such as RedNote\footnote{Also known as Xiaohongshu, \url{https://www.xiaohongshu.com}}. \red{The corpus was systematically sampled using relevant keywords (e.g., ``AI comics'') and restricted by inclusion criteria to original user-created comics with explicit generative AI tags or creator disclosures, covering diverse underlying models and spanning both STEM and humanities disciplines.} 
Second, we conducted artifact-elicited semi-structured interviews with 10 participants (aged 23--32, 5 male, 5 female) who had experience reading or creating AI-generated comics. To observe how current black-box AI models handle varying degrees of cognitive complexity, we selected two archetypal stimuli from our corpus using a Maximum Variation Sampling strategy: (1) an explanation of the Brain’s Attention System representing concrete, procedural, mechanistic knowledge, and (2) an explanation of Neo-Kantianism representing highly abstract concepts. Participants were asked to perform a think-aloud reading of these stimuli, followed by a discussion on their general experiences with AI-generated explanatory content.
\subsection{Findings}
\red{Two researchers analyzed interview transcripts and reading observations via inductive reflexive thematic analysis (Findings 1--2), and jointly open-coded the corpus, resolving disagreements in consensus meetings, to categorize generative failure modes (Finding 3).} Through \red{these analyses}, we identified three themes regarding the affordances and systemic failures of current AI-generated explanatory comics.

\textbf{Finding 1: The Democratization of Visual Exploration.} 
All participants agreed that the comic format significantly lowers the barrier to exploring dense knowledge. Prior to generative AI, human-illustrated explanatory comics were scarce and limited to mainstream topics. Participants expressed high enthusiasm for AI tools because they allow learners to transform any niche topic of interest into an engaging visual format, anytime, anywhere.

However, participants also implied that accessibility alone is insufficient: for visual exploration to be genuinely useful for learning, the generated comic must adopt a visual form appropriate to the source content, audience, and pedagogical context. This finding underscores the importance of treating \emph{visual style} not as a surface decoration but as a core pedagogical design variable.

\textbf{Finding 2: Lack of Trust in Content Accuracy.} 
A major pain point was the lack of trust. Lacking authoritative textual support, readers often doubted the accuracy of the knowledge depicted in AI-generated comics. The current output presents an all-or-nothing dichotomy: readers either grasp only a superficial visual summary or abandon the comic to decipher the originally obscure source text. As one participant noted: \textit{``When I was confused about the knowledge explained in the comic, I had no way to check if the illustration had a reliable source, which forced me to go back to the originally obscure text.''} This finding suggests that explanatory comics should not function as closed visual artifacts alone, but should preserve users' ability to inspect, trace, and verify how claims are grounded in the source material.

\textbf{Finding 3: Systemic Cognitive Translation Failures.} Crucially, when participants read complex expository texts (e.g., attention mechanisms and Neo-Kantianism), we observed that treating text-to-comic generation as a simple prompt-to-image black box leads to severe cognitive translation failures. Current AI generators exhibit three systemic flaws:
(1) \textbf{Metaphor Drift and Over-Analogy.} 
LLMs often fail to maintain a consistent cognitive metaphor. For instance, in one comic, a mechanism was mapped to a ``shield'' in one panel, but inexplicably transformed into a ``moat'' in the next, causing the reader's mental model to collapse. Furthermore, LLMs frequently forced unnecessary analogies onto literal entities (e.g., transforming a physical observatory into an unrelated abstract apparatus).
(2) \textbf{Imbalanced Modality Allocation.} 
AI generators struggle to determine narrative density—what should be drawn versus what should be written. This results in erratic pacing: some panels contain meaningless stock images, while others become a ``wall of text'' crammed into speech bubbles, defeating the purpose of visual explanation.
(3) \textbf{Broken Causal Logic.} 
The AI often oversimplifies crucial logical transitions while simultaneously hallucinating unnecessary background noise, breaking the structural causality required to understand step-by-step mechanisms.

\section{Design Space}
Our formative study reveals that generating explanatory comics cannot be a monolithic text-to-image task. Grounded in theories of multimedia learning~\cite{mayer2005cognitive,mayer2002multimedia,mayer2014incorporating} and affective design~\cite{plass2014emotional}, we formalize a \textbf{Design Space for Generative Explanatory Comics}. Directly addressing the pitfalls identified in our formative study, we organize this space into four interconnected dimensions. \revise{Table~\ref{tab:designspace} in Appendix~\ref{app:designspace} lists the values of each dimension.}

\vspace{-0.2em} 
\subsection{Dimension 1: Visual Style and Pedagogical Persona}\label{d1}
\vspace{-0.2em} 

The first design decision concerns the overall visual frame through which the explanation will be received. Grounded in emotional design principles~\cite{mayer2014incorporating}, establishing an appropriate and consistent visual tone constitutes a foundational design dimension to engage learners (\textbf{Finding 1}).

\vspace{6pt}
\noindent\textbf{Context-Aware Stylization.} Expository texts on the diverse, niche topics that readers want to explore vary widely across domains, intended audiences, and levels of formality—ranging from dense descriptions of quantum mechanics to everyday product manuals. A one-size-fits-all visual style cannot adequately accommodate these diverse contexts~\cite{mayer2014incorporating}. Therefore, a robust design space must account for style adaptability, for instance, employing a \textit{technical blueprint style} for engineering mechanisms, a \textit{minimalist flat style} for dense rule systems, or a \textit{vibrant cartoon style} for introductory narratives. \revise{Concretely, the style can come from a system preset, a user-written style description, or a previously generated comic.}

\vspace{6pt}
\noindent\textbf{Persona and Asset Integration.} Explanatory comics frequently rely on consistent characters to direct attention, provide commentary, and maintain narrative continuity. To achieve persona-driven learning, this dimension emphasizes controlled content integration. It involves mechanisms for anchoring the narrative to user-customizable, socially meaningful guides—for example, an organization mascot or a generated teaching character—thereby fostering trust and maintaining visual consistency.

\vspace{-0.2em}
\subsection{Dimension 2: Structural Extraction and Logical Representation}\label{d2}
\vspace{-0.2em}
Once the visual tone is established, the system must address the source text's unstructured, linear nature (\textbf{Finding 3}). Expository texts often contain filler words, background information, and enticing details that can distract from the core mechanisms~\cite{mayer2002multimedia}. Grounded in mental model theory~\cite{johnson1980mental}, this dimension defines how a generative system should distill text into a machine-readable form.

\vspace{6pt}
\noindent
\textbf{Key Entity Extraction and Typing.} A comic requires ``actors'' and a ``stage.'' \revise{The first decision in this dimension is which role each salient entity plays in the explanation, because the role determines how prominently and how dynamically the entity is drawn. We distinguish three role types. An \emph{Active Agent} initiates actions (e.g., ``contributors'' in a license, ``enzymes'' in a metabolic pathway) and is a natural focal subject of a panel. A \emph{Passive Artifact} is acted upon or transferred (e.g., ``source code,'' a ``substrate'') and is typically shown being handed over, changed, or used by an agent. A \emph{Context Stage} is the environment in which events unfold (e.g., a ``network perimeter,'' a ``cell membrane'') and is rendered as a setting that remains stable across panels.}

\vspace{6pt}
\noindent
\textbf{Logical Representation.} Explanations are driven by the underlying mechanisms connecting these entities over time and space.
\revise{We distinguish three types of relations. In a \emph{sequential} relation, A precedes B in time but does not bring B about, so the visual task is to make the order legible. In a \emph{causal} relation, A triggers a change of state in B, so both the trigger and the resulting state should be visible, for example as a before--after pair. A \emph{definitional} relation states attributes, scope, or background without implying temporal order, and is better summarized in a single panel than spread across a sequence.}

\vspace{-0.2em}
\subsection{Dimension 3: Visual Semantics and Metaphorical Mapping}\label{d3}
\vspace{-0.2em}
With the structural cognitive skeleton extracted, the subsequent challenge lies in mapping abstract textual entities to visual representations while maintaining verifiable links to the source material (\textbf{Finding 2}). Grounded in Conceptual Metaphor Theory~\cite{kovecses2016conceptual} and principles of human-AI trust~\cite{shneiderman2020human}, this dimension governs the end-to-end mapping process: from the initial translation of concepts into visuals (forward mapping) to the interactive traceability of these visuals back to the text (backward mapping).

\vspace{6pt}
\noindent
\textbf{Semantic Translation Strategies.} The system must determine how an entity is visually translated based on its level of abstraction. To prevent the AI from forcing unnecessary analogies onto literal entities, the design space parameterizes this translation into a spectrum of mapping values: literal representation for concrete physical referents (e.g., ``car engine''), metonymic representation for overarching categories (e.g., using a gavel to represent ``law'')~\cite{radden1999towards}, and metaphorical mapping for abstract mechanisms (e.g., mapping a ``network firewall'' to a ``club bouncer''). \revise{To make each mapping inspectable and to prevent metaphor drift, every non-literal mapping records the structural correspondence it relies on and its scope boundary.}

\vspace{6pt}
\noindent
\textbf{Metaphorical Coherence and Structural Alignment.} Generating a metaphor is insufficient if it breaks down over time~\cite{kovecses2016conceptual}. The visual metaphors must not only possess structural correspondence with the underlying logical relations, but must also maintain strict semantic consistency throughout the narrative sequence to prevent the collapse of the reader’s mental model.

\vspace{6pt}
\noindent
\textbf{Backward Traceability and Verifiability.} Because explanatory comics demand strict factual accuracy, relying solely on autonomous generation limits user agency. To ground the generated visual metaphors, the design space enforces a transparent, bidirectional mapping between the visual elements and their original sources.

\vspace{-0.2em}
\subsection{Dimension 4: Narrative Pacing and Cognitive Chunking}\label{d4}
\vspace{-0.2em}
Once visual semantics are established, our fourth dimension manages narrative pacing and information density—drawing on the multimedia segmenting principle~\cite{mayer2005cognitive} to minimize cognitive load by defining how explanatory content is cognitively chunked:

\vspace{6pt}
\noindent
\textbf{Micro-level Detailing.} Driven by causal or sequential logical relations, short and instructionally vital mechanisms (e.g., a three-step chemical reaction) require separate panels to explicitly depict each step. This fine-grained panelization supports the step-by-step construction of a mental model and proves highly effective when the procedural sequence itself is the primary learning objective.

\vspace{6pt}
\noindent
\textbf{Macro-level Abstraction.} Conversely, for definitional relations or extended chains that exceed working-memory limits, a continuous stepwise approach becomes detrimental. Instead, the system compresses the sequence into a high-level summary panel that illustrates global state changes rather than exhaustive sub-actions (e.g., summarizing the 10-step Krebs cycle as an energy-production factory), thereby prioritizing structural comprehension over exhaustive detail.

\section{\sys}
\label{sec:system}

\begin{figure}[h!] 
    \centering 
    \includegraphics[width=\columnwidth]{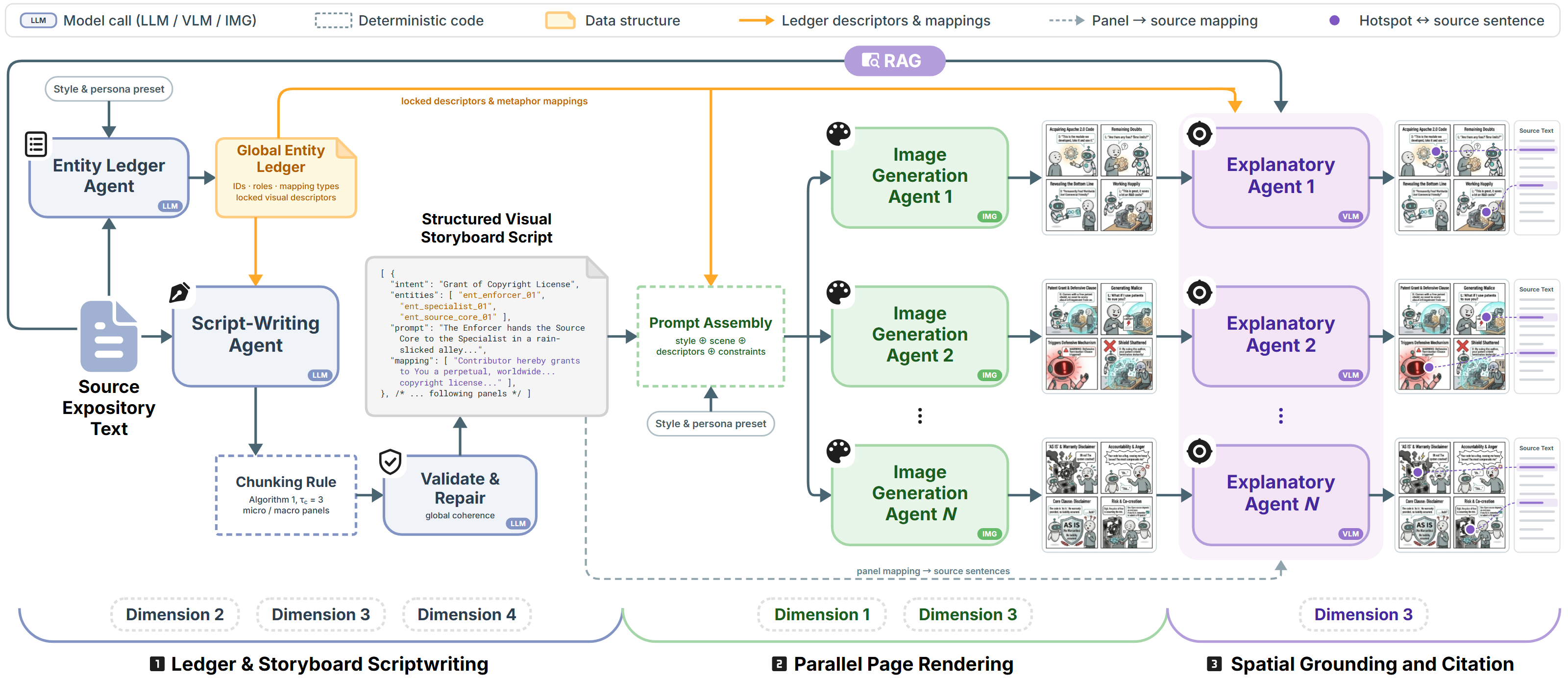} 
    \Description{Pipeline diagram with three stages from left to right. Stage 1: an Entity Ledger Agent builds a Global Entity Ledger, and a Script-Writing Agent, a chunking rule, and a Validate and Repair step produce a structured storyboard script in JSON. Stage 2: prompt assembly combines the style preset, scene, ledger descriptors, and constraints, and several image generation agents render comic pages in parallel. Stage 3: Explanatory Agents place hotspots on each page and link them to sentences in the source text. A legend distinguishes model calls, deterministic code, data structures, and the flows of ledger descriptors, panel-to-source mappings, and hotspot-to-sentence links.}
    \caption{An overview of the three-stage structured generation pipeline of \sys. \revise{Boxes and arrows distinguish model calls (LLM, VLM, image generation) from deterministic code (chunking, prompt assembly) and data structures. In Stage~3, hotspot citations are read deterministically from each panel's stored \texttt{mapping} field, whereas the top RAG connection supplies retrieved source passages for Page Lead generation.}} 
    \label{fig:flow} 
\end{figure}

\begin{figure*}[h!] 
    \centering 
    \includegraphics[width=0.85\textwidth]{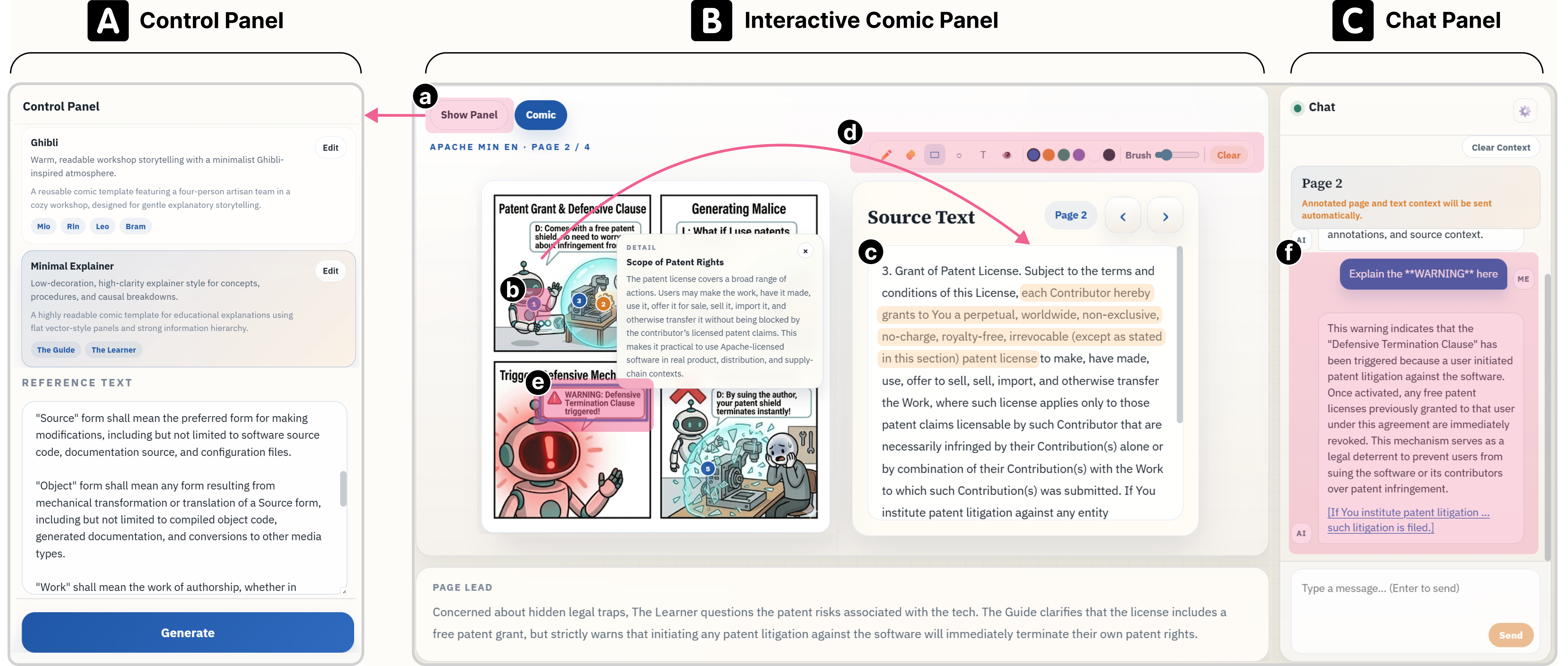} 
    \Description{Screenshot of the \sys reading interface with three labeled regions. A, the Control Panel on the left, lists style presets such as Ghibli and Minimal Explainer, a reference text box, and a Generate button. B, the Interactive Comic Panel in the middle, shows page 2 of a comic about the Apache patent clause, a page of four panels, with numbered hotspots, an open detail card, a warning sign circled with the annotation toolbar, a Source Text pane with a highlighted clause, and a Page Lead summary below the page. C, the Chat Panel on the right, shows the user's question about the circled warning and the AI answer with a link to the cited source sentence.}
     \caption{The reading interface of \sys. The Control Panel~\icon{A} configures visual styles, personas, resolution, and input text. The Interactive Comic Panel~\icon{B} displays the explorable comic, with a tab~\icon{a} linking to \icon{A}. Hotspots~\icon{b} explain metaphor mappings and highlight the corresponding Source Text~\icon{c}. A toolbar~\icon{d} lets users annotate or circle regions~\icon{e}, sending this visual context to the Chat Panel~\icon{C}. \icon{C} provides QA on these concepts, offering source-grounded explanations with citations~\icon{f}.}
    \label{fig:system} 
\end{figure*}

To operationalize the design space and address the cognitive challenges of reading complex expository texts, we developed \sys, a system that pairs a multi-agent generation pipeline (\autoref{fig:flow}) with an interactive reading interface (\autoref{fig:system}). The reading interface consists of three main components: a Control Panel for entering source text and guiding the comic generation style, an Interactive Comic Panel where the generated narrative is displayed and explored, and a Chat Panel used to converse with the AI assistant.

\subsection{Structured Generation Pipeline}
Figure~\ref{fig:flow} shows \sys's three-stage generation pipeline. This architecture decouples narrative planning from visual rendering, ensuring that the final output follows the cognitive constraints defined in our design space.

\textbf{Step 1: Ledger \& Storyboard Scriptwriting (\autoref{fig:flow}-\icon{1}}). 
The pipeline first converts the original expository text into a structured visual storyboard script. Before planning pages, an entity-ledger agent extracts key entities (assigned IDs such as E1, E2) into an immutable Global Entity Ledger with locked visual descriptors, functional roles, and scope boundaries (Appendix A.4.1–A.4.2). Then, the script-writing agent analyzes the logical flow of the text. It establishes chains of relationships and assigns an information density to each scene. \revise{Chains of at most $\tau_c = 3$ steps receive one panel per step, and longer chains are condensed into a summary panel (Appendix~A.4.7).} \revise{Finally, a validate-and-repair step checks the draft script for problems such as entity IDs absent from the ledger, panels without source sentences, and contradictions between panels, and revises the affected panels; it cannot alter ledger mappings. The resulting storyboard script (Appendix~A.4.3) records the entity IDs, relation type, and source sentences of each panel.}

\textbf{Step 2: Parallel Page Rendering (\autoref{fig:flow}-\icon{2}).}  
To reduce latency without losing coherence, image-generation agents render pages in parallel from the JSON storyboard. The number of panels on each page is not fixed; the storyboard agent sets it according to the chosen style. All agents share the Global Entity Ledger: if the ledger defines ``Source Core'' as a glowing blue cube, that locked descriptor is injected into every prompt citing it. 

\textbf{Step 3: Spatial Grounding and Citation (\autoref{fig:flow}-\icon{3}).}  
The final step transforms the static images into interactive, verifiable learning artifacts. As the Explanatory Agent, a vision-language model (VLM) scans the generated images to locate the requested metaphorical entities. It computes and outputs the relative spatial coordinates of each key object. \revise{It then links each hotspot to the source sentences stored in the \texttt{mapping} field of its panel script (Appendix~A.4.5), which form the final source-text citations.} \revise{Alongside the hotspots, each Explanatory Agent writes the page's \emph{Page Lead}, a one- to two-sentence summary of what the page explains, from the page image, its panel mappings, and the retrieved source passages. The interface shows the Page Lead below each page (Section~\ref{sec:interface}).}

\subsection{Interactive Reading Interface}\label{sec:interface}
Addressing the epistemic trust deficit (\textbf{Finding 2}) identified in our formative study, \sys transforms generated comics from static images into an explorable, bidirectional learning canvas.

\textbf{One-click on-demand mode.}
The system is designed to work as a browser extension. When users encounter complex text while reading in the browser, they can generate the corresponding comic in a single click through our system, following the aforementioned workflow. Users can choose default styles (including visual style, character setup, etc.), enter their own preferred style descriptions, or select an existing style from previously generated instances.

\textbf{Bidirectional semantic traceability.}
\sys dynamically links visual outputs to the source text. Using the spatial coordinates and metadata generated in the pipeline's final step, key entities in the comic pages are rendered as hotspots. When readers click a visual element (\autoref{fig:system}-\icon{b}), the interface immediately highlights the corresponding exact sentence and its associated explanation in the adjacent document page (\autoref{fig:system}-\icon{c}).

\textbf{Canvas-based querying and redraw.}
The interface provides a free-form drawing tool (\autoref{fig:system}-\icon{d}) that lets readers interact with any part of the canvas. Readers can circle an ambiguous region (\autoref{fig:system}-\icon{e}) and ask questions (\autoref{fig:system}-\icon{f}). The system captures the cropped image and the user’s query, routing them to a RAG-driven Spatial Localization Agent to provide contextual, conversational clarifications based on the source text. Meanwhile, readers can also instruct the agent to regenerate the page.

\subsection{System Walkthrough}
\label{sec:worked-example}
\revise{We use a passage from Section~3 of the Apache License~2.0 to demonstrate \sys through an example; the passage grants a patent license ($S_1$) and terminates it if the licensee initiates patent litigation ($S_2$).} Consider Leo, a developer struggling with the license's abstract legal jargon. Using the \sys extension, he selects a ``minimalist science-communication'' preset to generate a visual narrative. \revise{The entity ledger maps \emph{patent license} (E4, Passive Artifact) to a \emph{shield} that protects its holder and can be withdrawn. The script-writing agent labels $S_1$ definitional and $S_2$ causal, so the chunking rule condenses $S_1$ into one macro panel and splits $S_2$ into three micro panels, each storing its source sentence. On the rendered page (\autoref{fig:system}-\icon{B}), the shield receives the same locked descriptor in every panel in which it appears, and the Explanatory Agent links its hotspots in P1 and P4 to $S_1$ and $S_2$, respectively. The full ledger entry, panel specifications, and hotspot metadata are listed in Appendix~\ref{app:worked}.}

Instead of passively reading, Leo actively deconstructs the concepts: when unsure about the legal weight of the depicted ``patent shield,'' he clicks it \revise{to reveal the linked source clause} (``each Contributor hereby grants to You \ldots''). Later, encountering a nameplate labeled ``Original Notice,'' he uses the canvas tool to circle it and asks the chat panel how this rule applies to projects without a UI. \revise{The Q\&A Assistant retrieves Apache Section~4(d) and explains that the notices can instead be placed in a NOTICE file or the documentation.}

\section{Expert Evaluation}
\label{sec:techevaluation}

To empirically validate whether our design space effectively addresses the cognitive translation failures identified in our formative study, we conducted an expert evaluation. Our primary objective is to compare the structural and pedagogical quality of comics generated by \sys against a standard AI-generated baseline.

\subsection{Evaluation Setup}

We constructed a dataset of 18 generation trials using complex expository texts (including the Apache 2.0 license, mechanical lock principles, and the Heimlich maneuver). To isolate the effects of our structured process, we used the same image-generation agent (Gemini 3.1 Pro Image) and enforced a strict one-shot generation protocol across all conditions without any regeneration. Under this constraint, we compared two distinct strategies: (1) \textbf{Baseline (Direct Prompting). }The Large Language Model (LLM) is prompted to directly generate a comic storyboard script from the source text, which is then fed into the image generation agent. This process bypasses our explicit entity extraction, metaphor mapping, and global context injection. (2) \textbf{Our Approach (\sys). }The source text is processed through our complete multi-step pipeline (detailed in Section~\ref{sec:system}). \revise{For each text and each of the three script-writing models, we generated one baseline comic and one \sys comic from the same text with the same model, yielding 9 pairs (3 per model; 18 comics in total).}

To verify the pipeline's robustness across different underlying foundation models, the script-writing agent is evenly distributed among three LLMs, including both closed-source and open-source models: GPT-5.4, Gemini 3.1 Pro, and GLM-5. The outputs were \revise{rated without condition labels} by three external experts in education and information visualization\revise{, who were not told any details of how \sys works, although entity IDs printed in \sys's output may have revealed the condition}. \revise{All three experts had at least three years of experience in their fields and were familiar with the content of the three source texts.} \revise{The evaluation was approved by our university's IRB; Appendix~\ref{app:rubric} describes the experts' backgrounds.} They rated the results on a 5-point Likert scale based on criteria derived from our formative study requirements: \textit{Information Fidelity} (accuracy and absence of hallucinations), \textit{Narrative Pacing} (information chunking and modality allocation), \textit{Metaphor Appropriateness} (consistency and logical soundness of visual analogies), and \textit{Pedagogical Effectiveness}. \revise{Each of the three experts rated all 18 comics. For analysis, we averaged the three experts' ratings of each comic and compared the 9 pairs using Wilcoxon signed-rank tests.} They were provided with detailed scoring criteria for these indicators (see Appendix~\ref{app:rubric}).

\begin{figure*}
  \includegraphics[width=0.9\textwidth]{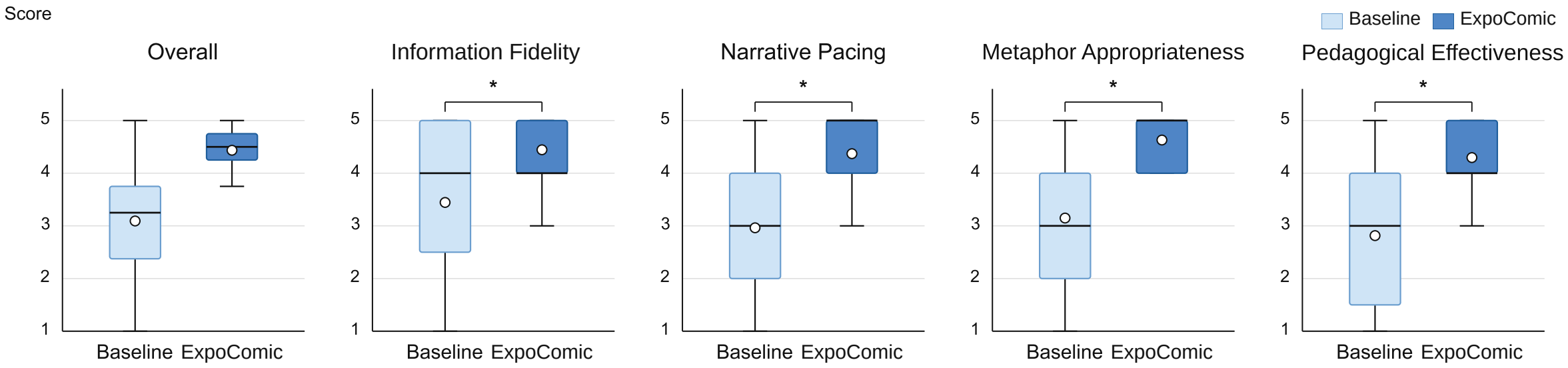}
  \Description{Five box plots of expert ratings on a 1 to 5 scale, each comparing Baseline and \sys: Overall, Information Fidelity, Narrative Pacing, Metaphor Appropriateness, and Pedagogical Effectiveness. An asterisk marks each of the four tested dimensions; Overall has none. In every plot the \sys box is higher and narrower than the Baseline box. \sys means range from 4.30 to 4.63; Baseline means range from 2.81 to 3.44.}
  \caption{\revise{The distribution of individual expert ratings (27 per condition: 9 comics $\times$ 3 experts). Statistics in Table~\ref{tab:expert} are computed on per-comic means (9 pairs). Overall is the mean of the four dimensions and was not tested separately. *: Holm-adjusted $p < .05$ (exact Wilcoxon signed-rank tests).}}
  \label{fig:tech}
\end{figure*}

\begin{table}[t]
\centering\small
\caption{The expert ratings of the nine comic pairs, averaged over the three experts per comic. $p$-values are from exact Wilcoxon signed-rank tests, Holm-adjusted across the four dimensions; $r$ is the matched-pairs rank-biserial correlation; HL is the Hodges--Lehmann estimate of the paired difference. Overall is the mean of the four dimensions and was not tested separately.}
\label{tab:expert}
\begin{tabular}{@{}lccccc@{}}
\toprule
Dimension & \sys $M$ ($SD$) & Baseline $M$ ($SD$) & HL [95\% CI] & $r$ & $p_{\text{Holm}}$ \\
\midrule
Information Fidelity & 4.44 (0.29) & 3.44 (1.11) & 1.00 [0.33, 1.83] & .91 & .035 \\
Metaphor Appropriateness & 4.63 (0.26) & 3.15 (1.03) & 1.50 [0.67, 2.33] & 1.00 & .016 \\
Narrative Pacing & 4.37 (0.48) & 2.96 (0.92) & 1.50 [0.50, 2.17] & .94 & .035 \\
Pedagogical Effectiveness & 4.30 (0.26) & 2.81 (1.24) & 1.50 [0.50, 2.67] & .93 & .035 \\
\midrule
Overall & 4.44 (0.22) & 3.09 (0.99) & -- & -- & -- \\
\bottomrule
\end{tabular}
\end{table}

\subsection{Results and Analysis}

\revise{Inter-rater reliability was high (ICC(2,$k$) = 0.860). We computed the ICC with a two-way random-effects, absolute-agreement model on the 18 comics rated by the three experts. As shown in \autoref{fig:tech} and Table~\ref{tab:expert}, \sys comics were rated higher on all four dimensions (Holm-adjusted $p \leq .035$), with paired differences of 1.0--1.5 points on the 5-point scale. The confidence intervals are wide, and these results describe the texts and models we tested rather than establishing a general advantage. Overall, \sys achieved an average score of $4.44$ out of 5, compared to $3.09$ for the baseline, and \sys's ratings also varied less across comics (Table~\ref{tab:expert}).}

\begin{itemize}[leftmargin=*, itemsep=0pt, parsep=0pt, topsep=0pt, partopsep=0pt]
    \item \textbf{Information Fidelity (\sys: $4.44$ vs. Baseline: $3.44$):} By extracting explicit logic graphs via the script-writing agent, \sys preserves key causal chains\revise{: no expert rated an \sys comic below 3 (``acceptable'': noticeable omissions or minor hallucinations; $min=3.0$)}, whereas the baseline frequently exhibited fatal hallucination errors ($min=1.0$). \revise{Section \ref{sec:audit} presents the audit results of specific errors in these comics.}

    \item \textbf{Metaphor Appropriateness (\sys: $4.63$ vs. Baseline: $3.15$):} This metric showed one of the largest gains. The baseline suffered from severe ``metaphor drift,'' assigning contradictory visual symbols to the same concept across panels. By locking metaphor mappings to a global state, \sys produced highly consistent visual analogies.

    \item \textbf{Narrative Pacing (\sys: $4.37$ vs. Baseline: $2.96$):} Baseline outputs often rambled (averaging 8.7 pages) with illogical transitions. Our chunking strategy effectively condensed narratives (averaging 5.9 tightly paced pages), ensuring balanced modality allocation and guiding the reader’s working memory.

    \item \textbf{Pedagogical Effectiveness (\sys: $4.30$ vs. Baseline: $2.81$):} The baseline failed as an instructional tool, often increasing reader confusion. In contrast, experts rated \sys as highly effective at lowering the cognitive barrier for processing dense explanatory texts.
\end{itemize}

\revise{The gains appeared with each of the three script-writing models. Each model contributed only three pairs, so the per-model results below are descriptive.} For the proprietary models, the pipeline improved both quality and stability: GPT-5.4 improved from $M = 3.83$ to $M = 4.50$, and Gemini 3.1 Pro improved from $M = 3.33$ to $M = 4.53$\revise{; their standard deviations fell from 0.50 to 0.08 and from 0.67 to 0.27, respectively}. More notably, the open-weight GLM-5, which severely struggled at baseline ($M = 2.11$), achieved $M = 4.28$ through \sys, \revise{and its standard deviation fell from 0.95 to 0.25}.

Beyond expert ratings, system metrics validate our design trade-offs. While our structured script-writing requires more time (67.0s vs. the baseline's 38.7s), this computational overhead is the cost of the structured steps aimed at higher factual fidelity. Supported by parallelized image generation (averaging 47.8s), \sys produces higher-rated, source-linked visual narratives.

\section{User Study}
\label{sec:userstudy}

To evaluate the effectiveness of \sys in facilitating the comprehension of complex expository texts, we conducted an \revise{IRB-approved} within-subjects user study. The primary objective was to assess whether \revise{\sys's reading interface improves comprehension quiz performance and reduces perceived workload} compared to a traditional AI-assisted reading workflow. We recruited 16 participants (8 female, 7 male, 1 non-binary; aged 22--31, M=25, SD=3) through campus and online advertisements. Participants came from diverse academic backgrounds, including Computer Science (N=5) and Education (N=3), among others. They were compensated 12 USD for their time. More detailed participant information is provided in Appendix A.

\subsection{Study Design}

To test the systems' ability to handle dense abstractions and multi-step causal chains, we selected excerpts from two notoriously complex software licenses: \textit{the Apache License 2.0}\footnote{\url{https://www.apache.org/licenses/LICENSE-2.0}} and \textit{the GNU General Public License (GPLv3)}\footnote{\url{https://www.gnu.org/licenses/gpl-3.0.html}}.
All participants were self-reported novices to these agreements. For each license, we extracted core subsections (Apache §1–9, GPLv3 §0–2, 4–6, 11, 16) that contain complex logical conditions (e.g., distribution and liability rules). \revise{Both conditions presented the same excerpt of each license.} 

Participants were asked to read the text and use the given system to understand the core concepts. To simulate authentic reading behavior, participants were explicitly instructed: \textit{``As soon as you feel you have understood the material, or if you feel bored/tired, you may stop reading at any time.''} Immediately after exiting the reading interface, they were asked to complete a 10-question multiple-choice quiz (without referring back to the text) consisting of factual and scenario-based application questions. \revise{The quiz items were constructed by one author using only the text, without referring to the generated comics. The distractors are based on common misconceptions about licenses. Another author verified the questions and answers against the license (detailed in Appendix~\ref{app:quiz}).}

We employed a within-subjects design comparing two reading conditions, both with Gemini 3.1 Pro as the conversational AI assistant: \sys, our full system, and a Baseline (Text + Domain-Injected AI) that presents only the original text alongside the AI assistant.
\revise{Table~\ref{tab:conditions} lists the features available in each condition. Because the interfaces differ in several features, the study evaluates \sys as a whole rather than the contribution of the comics alone.}

\begin{table}[t]
\centering\small
\caption{\revise{The features available in each condition of the user study.}}
\label{tab:conditions}
\begin{tabular}{@{}p{0.44\linewidth}p{0.27\linewidth}p{0.22\linewidth}@{}}
\toprule
Feature & \sys{} & Baseline \\
\midrule
Full source excerpt on screen & Yes, in the Source Text pane & Yes, as one scrolling text \\
Comic pages & Yes & No \\
Page Lead under each page & Yes & No \\
Clickable key points (hotspots) linked to source sentences & Yes & No \\
Paging & By comic page & No \\
Chat assistant (Gemini 3.1 Pro, given the source text) & Yes & Yes \\
Circling a region to ask about it & Yes & No \\
Page redraw & Not used in the study & No \\
\bottomrule
\end{tabular}
\end{table}

The study lasted about 60 minutes on average. After signing a consent form and completing a 5-minute tutorial, participants completed the two reading tasks. To mitigate learning and fatigue effects, both the system order (Baseline vs. \sys) and the reading materials (Apache vs. GPLv3) were fully counterbalanced using a Latin square design. After each condition, participants took the quiz and completed subjective questionnaires. The session concluded with a 15–20 minute semi-structured interview to discuss their reading strategies, trust in the system, and the perceived effectiveness of visual metaphors.

\subsection{Measures}

We employed a mixed-methods approach to capture a holistic view of the user experience:
(1) \textbf{Objective Metrics}: We recorded quiz accuracy, task time, and interaction logs, including the number of AI queries and text-to-visual traceability interactions in \sys.
(2) \textbf{Subjective Metrics}: Participants completed the standard NASA-TLX questionnaire~\cite{hart1988development} 
to assess subjective workload. 
Participants also completed a custom 14-item, 7-point Likert questionnaire (1 = strongly disagree, 7 = strongly agree), informed by the System Usability Scale (SUS) and covering comprehension and efficacy, trust and traceability, cognitive load and reading time, and usability. Q1--Q9 compared both conditions, while T1--T5 evaluated \sys's visual and interactive features. The complete items are shown in Table~\ref{tab:questionnaire} in Appendix~\ref{app:userstudy}. Post-study interviews were analyzed using thematic analysis~\cite{braun2006using}.

\subsection{Quantitative Results}\label{sec:quant}

\begin{figure}
  \includegraphics[width=0.8\columnwidth]{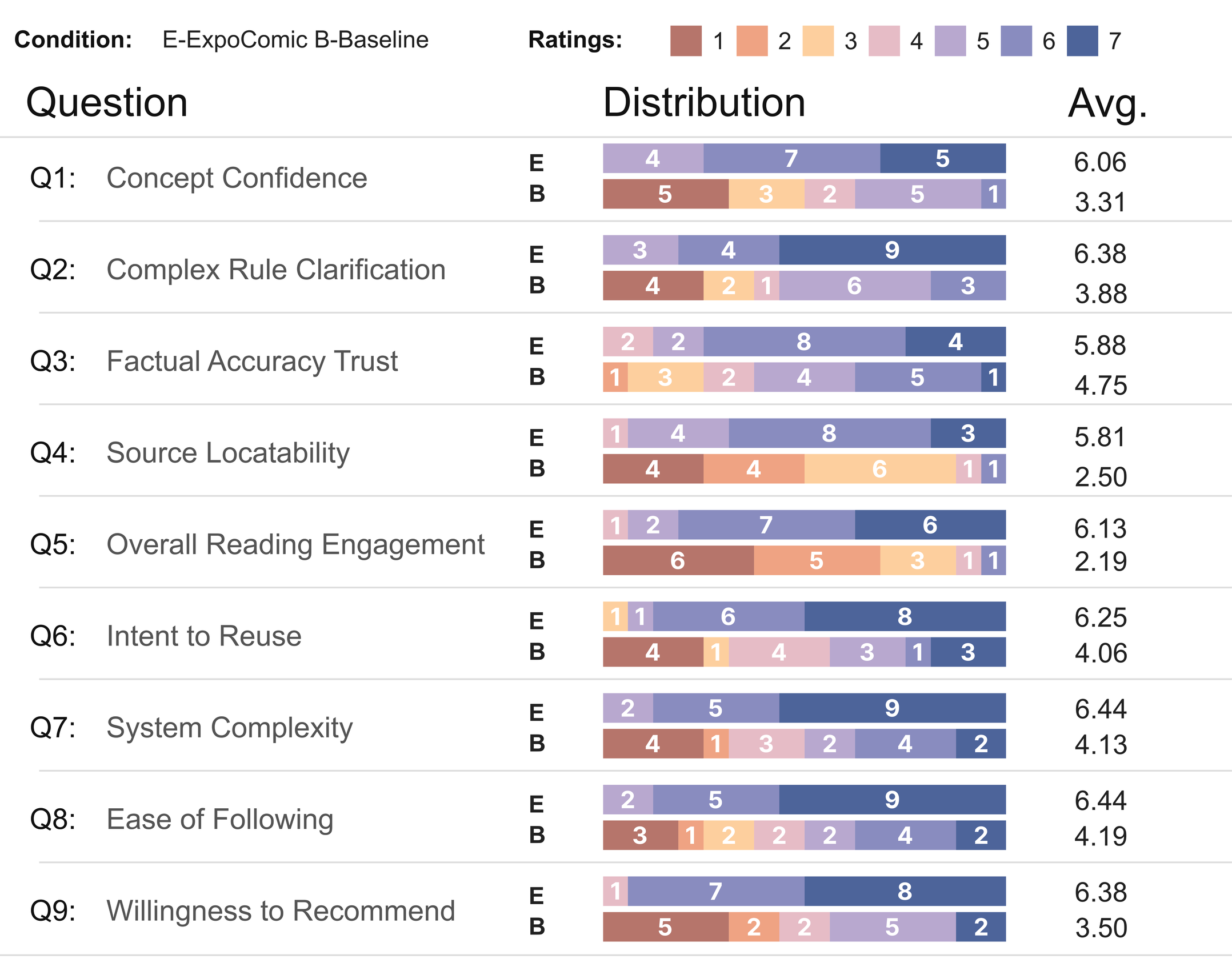}
  \Description{Stacked horizontal bar chart of 7-point ratings for questionnaire items Q1 to Q9, with one bar for \sys (E) and one for Baseline (B) per item and the mean rating on the right. \sys ratings are concentrated between 5 and 7 for every item, with means from 5.81 to 6.44; Baseline ratings spread across the whole scale, with means from 2.19 to 4.75. Q7 is shown reverse-scored.}
  \caption{The results of the subjective questionnaire in the user study, comparing the \sys (E) and Baseline (B) conditions. The stacked bar charts display the distribution of ratings on a 7-point Likert scale (1 = strongly disagree/lowest, 7 = strongly agree/highest), alongside the average scores for each question. \revise{Q7 is reverse-coded and is shown reverse-scored (8~$-$~rating), so higher values are more favorable for every item; the original wording is in Table~\ref{tab:questionnaire}. \sys was rated higher on all nine items (Wilcoxon signed-rank tests, Holm-adjusted $p < .05$.}}
  \label{fig:both_study}
\end{figure}

Given our within-subjects design, we analyzed continuous objective metrics (quiz scores and task completion time) using paired-samples t-tests, and ordinal subjective ratings (NASA-TLX and Likert scales) using Wilcoxon signed-rank tests. All reported p-values are two-tailed with an alpha level of .05. \revise{Appendix~\ref{app:userstudy} reports the standard deviations and confidence intervals and details the regression, multiple-comparison correction, and effect sizes.}

\vspace{6pt} \noindent\textbf{Task Performance.} Objective quiz results demonstrated that \revise{\sys's reading interface} significantly improved participants' reading comprehension of complex expository texts. Participants achieved significantly higher accuracy scores when using \sys compared to the baseline condition ($M_{expo}=85.00$ vs. $M_{base}=68.13$; \revise{$t(15)=3.23$,} $p=.006$\revise{, $d_z=0.81$}). This objective performance gap \revise{indicates that \sys's reading interface} fosters a deeper understanding of multi-step logical chains compared to the baseline. 

To ensure the robustness of our findings, we analyzed potential confounding factors related to the study design. There was no significant difference in performance based on the reading materials ($M_{Apache}=75.63$ vs. $M_{GPL}=77.50$; \revise{$t(15)=-0.28, p=.79$}). Furthermore, we found no significant ordering effect between the first task and the second task ($M_{First}=79.38, M_{Second}=73.75$; \revise{$t(15)=0.85, p=.41$}). \revise{A regression on sequence and license confirmed the condition effect (16.9 points, $p = .008$) and found no condition-by-order interaction ($p = .31$; Appendix~\ref{app:userstudy}).}

\vspace{6pt} \noindent\textbf{Reading Time. }
The log data revealed that participants spent significantly more time with \sys compared to the baseline ($M_{expo}=\text{10.56 minutes}$ vs. $M_{base}=\text{6.44 minutes}$; \revise{$t(15)=4.06$,} $p=.001$\revise{, $d_z=1.01$}). Our survey (Q5) also shows participants strongly agreed that \sys offers a highly engaging reading experience ($M_{expo}=6.13$ vs. $M_{base}=2.19, p < .001$). 
Under the baseline condition, participants often relied on fluent LLM summaries and prematurely terminated the task, believing they had ``understood enough,'' reflecting an illusion of explanatory depth~\cite{rozenblit2002misunderstood, Messeri2024Artificial}.
\revise{In a mixed model with condition, sequence, material, and reading time, the condition effect remained (19.1 points, $p = .003$; Appendix~\ref{app:readtime}), although this does not separate the score gain from the longer reading time.}

\begin{figure}
  \includegraphics[width=0.8\textwidth]{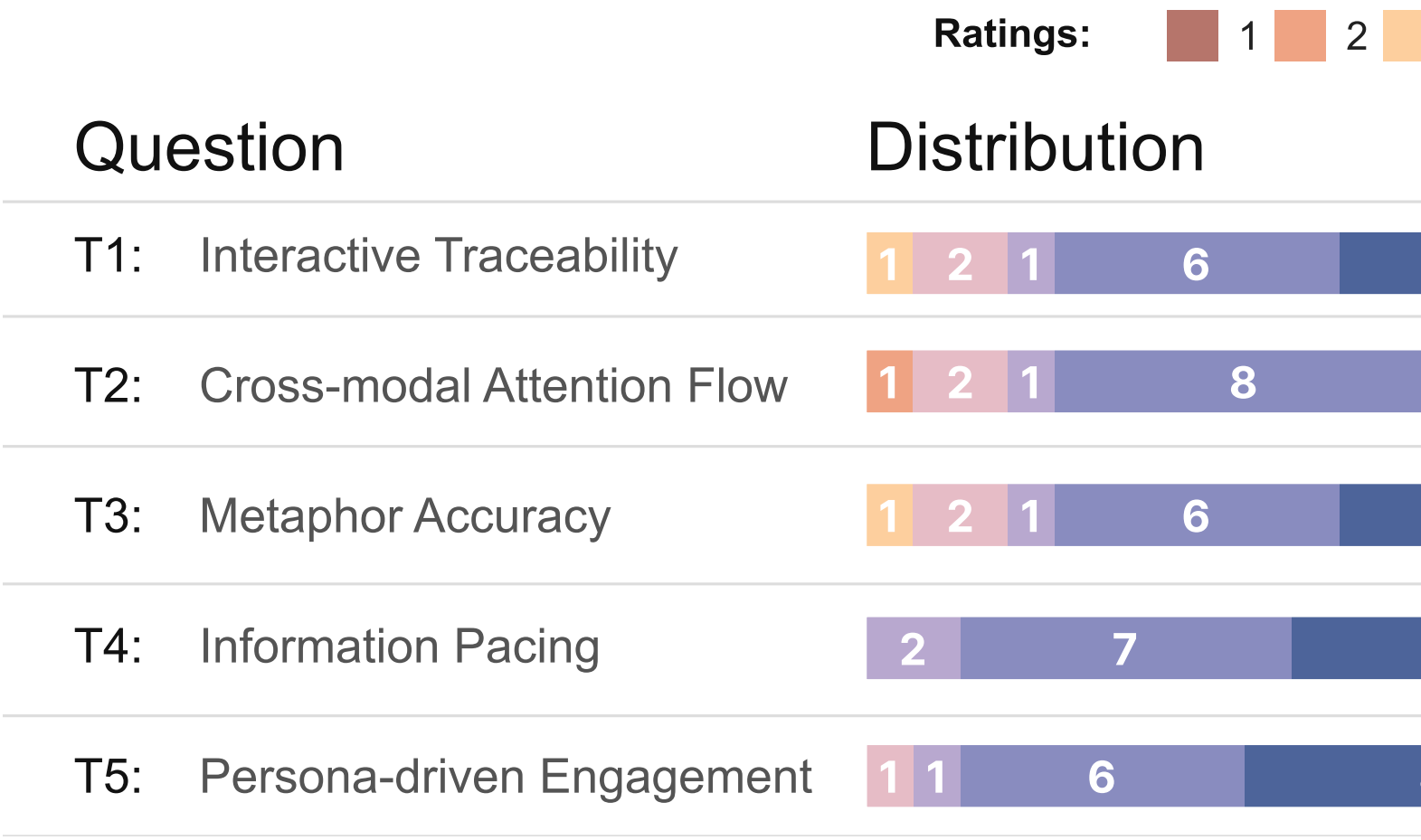}
  \Description{Stacked horizontal bar chart of 7-point ratings for items T1 to T5, answered only after the \sys condition: Interactive Traceability (mean 5.88), Cross-modal Attention Flow (5.69), Metaphor Accuracy (5.88), Information Pacing (6.31), and Persona-driven Engagement (6.31). Most ratings are 6 or 7.}
  \caption{The subjective user ratings on a 7-point Likert scale evaluating design features specific to the \sys condition. The results indicate highly positive user reception across all dimensions.}
  \label{fig:expo_only_survey} 
\end{figure}

\vspace{6pt} \noindent\textbf{Cognitive Workload.}
Despite the longer reading time, \sys did not induce fatigue. \revise{\sys received lower ratings on five of the six NASA-TLX subscales (Table~\ref{tab:tlx} in Appendix~\ref{app:userstudy}; Holm-adjusted $p \leq .012$); the difference in Performance was not significant ($p = .074$).} Specifically, participants reported lower \textit{Mental Demand} ($M_{expo}=7.63$ vs. $M_{base}=13.63$, \revise{$p=.002$}) and notably lower \textit{Temporal Demand} (time pressure) ($M_{expo}=7.31$ vs. $M_{base}=13.75, p=.003$). This aligns with our survey results where participants strongly agreed that \sys's pacing effectively managed their cognitive load (T4: $M=6.31$, \autoref{fig:expo_only_survey}). \revise{Together, these ratings suggest that using \sys's reading interface imposed lower perceived workload than the text-and-chat baseline.}

\vspace{6pt} \noindent\textbf{Information Traceability.}
\revise{Participants rated both source locatability (Q4: $M_{expo}=5.81$ vs. $M_{base}=2.50, p < .001$) and perceived factual accuracy (Q3: $M_{expo}=5.88$ vs. $M_{base}=4.75, p=.014$) higher with \sys than with the baseline, and rated the interactive tracing feature as helpful for resolving confusion (T1: $M=5.88$). Even though the baseline displayed only the source text, participants found it hard to locate specific clauses within a long, unindexed legal document.}

\vspace{6pt} \noindent \textbf{System Usability.}
Usability ratings were also positive: participants rated the system as easy to understand and follow (Q8: $M_{expo}=6.44$ vs. $M_{base}=4.19$, \revise{$p=.004$}), expressed a high willingness to recommend it to peers (Q9: $M_{expo}=6.38$ vs. $M_{base}=3.50, p < .001$), and gave low scores on the reverse-coded unnecessary complexity item (Q7: $M_{expo}=1.56$ vs. $M_{base}=3.88$, \revise{$p=.004$}), confirming that our design space translates into an accessible and desirable user experience. \revise{Figure~\ref{fig:both_study} shows Q7 reverse-scored (6.44 vs.\ 4.13).}

\subsection{Qualitative Results}

We identified three themes from the post-study interviews and open-ended responses.

\vspace{6pt} \noindent\textbf{Theme 1: Grounding Abstract Concepts via Visual Metaphors.}
Under the baseline condition, even with access to a domain-injected AI assistant, participants struggled to engage in deep exploration. A recurring issue was the ``blank canvas problem'': faced with dense text, users could not articulate their confusion, limiting their interactions to generic prompts such as ``summarize this paragraph.'' \sys changes the interaction dynamics between humans and artificial intelligence. By transforming abstract legal concepts into concrete visual metaphors, the system helps link the new and complex ideas in the expository texts with what users already know. This makes it easier to comprehend abstract concepts while providing perceptible ``anchors'' that help users identify exactly what they still need to clarify. As P12 succinctly summarized: \textit{``The comics and key points let me know what I don't know.''}

For novices, these visual anchors provided crucial cognitive scaffolding. For instance, P3 struggled to formulate questions beyond basic definitions in the baseline. However, in \sys, she used a specific comic panel to anchor her query: \textit{“What does it mean when it says ‘this machine is being sold’?”} This specific prompt encouraged the AI to explain the formal concept of software “distribution,” enabling P3 to actively test knowledge boundaries (e.g., “What exactly counts as private use?”).

\sys also enabled deeper knowledge disclosure for advanced users. P10 (a philosophy PhD candidate) used the visual narrative to quickly build a high-level mental model of the GPL license, then actively probed the AI about unpictured boundary conditions (e.g., penalties and distribution limits). By actively investigating these boundaries, P10 confidently and successfully answered a highly nuanced edge-case question regarding SaaS deployment—which only 6 of the 16 participants answered correctly. 

\vspace{6pt} \noindent\textbf{Theme 2: Facilitating Macro-to-Micro Reading Strategies.}
\sys fundamentally altered reading strategies by offering
macro-to-micro cognitive scaffolding. Rather than reading linearly, users treated the comic as an advance organizer. P11 noted the visual coherence established a ``general logic in mind.'' Once this high-level schema was built, users transitioned to a detailed learning phase. P4 described this strategy: \textit{``The first pass built the impression, and the second pass involved carefully studying the traceability points.''} This deep engagement is supported by system logs, showing users examined an average of 13.3 out of 16 hotspots.

As for specific reading strategies, we observe that most users actively leverage the complementary features of the two modalities. \revise{P8 and P9 both made the same point: images helped them judge the overall purpose, while text helped them focus on specific details.} This sharply contrasts with the baseline condition, where LLM text summaries failed to reduce cognitive load. As P14 insightfully summarized: \textit{``The text-based LLM just turned a pile of complex stuff into another pile of complex stuff.''} Unlike text-only summaries, \sys's structured visual narratives provide the necessary dimensionality reduction for true comprehension.

\vspace{6pt} \noindent\textbf{Theme 3: Enabling Affective Engagement and Personalized Narratives.}
The baseline approach induced stress that suppressed exploration, with P12 noting it ``\textit{felt exactly like taking an exam... I didn't even dare to ask the AI questions.}'' In contrast, \sys not only alleviated this anxiety but also fostered sustained interest and spontaneous moments of amusement. For instance, while reading the Apache license using \sys, P8 exhibited high engagement, thinking aloud with surprise: \textit{``Wow, this license lets you do almost anything!''} Later, when encountering a visual metaphor illustrating the ``no liability'' clause—depicted as a software-representing machine gear exploding in the protagonist's face—P8 chuckled and exclaimed, \textit{``Haha, the software is broken!''} Such affective reactions demonstrate how \sys transforms intimidating texts into an approachable and emotionally resonant experience.

Consequently, users preferred \sys's minimalist default over hyper-realistic AI aesthetics, as it effectively lowered ``visual pressure'' (P12). Instructionally, this mitigates the seductive detail effect~\cite{park2015cognitive} by stripping extraneous noise, allowing users to allocate working memory to logical relationships while minimizing initial friction (P5). Still, users valued stylistic flexibility: P12 felt custom styles make simple texts entertaining, and P3 noted comparing multiple styles leaves a ``deeper impression.'' This highlights the need for both a low-friction default and a flexible design space.

\section{Content Fidelity Audit}
\label{sec:audit}
\revise{The expert evaluation (Section~\ref{sec:techevaluation}) and the user study (Section~\ref{sec:userstudy}) both relied on generated comics, but neither checked them for specific errors: expert ratings judge each comic as a whole, and the quiz tests only the content its items cover. After completing both, we therefore audited every comic used in them: the 18 comics from the expert evaluation (9 baseline, 9 \sys) and the 2 comics read in the user study (139 pages, 401 panels in total).}

\revise{\textbf{Procedure.} Before coding, we fixed four error types (Table~\ref{tab:audit}) through discussion. Both coders are external experts in visualization who also participated in the expert evaluation (\autoref{sec:techevaluation}). Agreement between the coders was Cohen's $\kappa = 0.461$ for error codes and $\kappa = 0.961$ for hotspot codes, and disagreements were resolved by discussion. Appendix~\ref{app:audit} gives the full procedure, the errors found, and examples.}

\begin{table}[t]
\centering\small
\caption{\revise{The error types defined before coding, and the errors found. Each cell gives the number of errors, with severe errors in parentheses. Hotspot checks apply only to \sys{} and are pooled across its 11 comics.}}
\label{tab:audit}
\begin{tabular}{@{}>{\raggedright\arraybackslash}p{2.7cm}>{\raggedright\arraybackslash}p{5.2cm}ccc@{}}
\toprule
 & & \multicolumn{2}{c}{Expert evaluation} & User study \\
\cmidrule(lr){3-4}
Error type & Definition & Baseline (9) & \sys{} (9) & \sys{} (2) \\
\midrule
Misleading metaphor & A metaphor adds, drops, or changes a condition, scope, party, or relation of the source, or one concept is shown through several inconsistent metaphors. & 5 (3) & 2 (2) & 1 (0) \\
Omitted condition & A panel explains a rule or step but leaves out a condition or exception stated in its source passage. & 2 (1) & 4 (1) & 3 (0) \\
Factual error: contradiction & Two parts of the comic (two panels, or a panel and its Page Lead) state incompatible things. & 5 (5) & 2 (1) & 0 (0) \\
Factual error: inconsistent with the source & Any other statement or depicted relation that contradicts the source text or states a rule or outcome the source does not contain. & 13 (10) & 12 (6) & 2 (1) \\
Render error & Text in the image is misspelled, garbled, duplicated, or cut off, or shows an internal entity ID; or a character or object is drawn wrongly, such as two characters merged into one. & 4 (0) & 14 (0) & 1 (1) \\
\midrule
All errors (severe) & & 29 (19) & 34 (10) & 7 (2) \\
\midrule
Hotspots correct & Placed on the entity it describes, with linked sentences that support its explanation. & -- & \multicolumn{2}{c}{232/245} \\
Hotspot deviations & Minor (severe) deviations from the above. & -- & \multicolumn{2}{c}{13 (0)} \\
\bottomrule
\end{tabular}
\end{table}

\revise{\textbf{Results.} Of the 245 hotspots, 232 (94.7\%) were accurately placed and supported by their linked sentences; the other 13 showed minor spatial offsets, and none had severe errors or unsupported source links. Across the two user-study \sys comics, the audit found seven errors, two of them severe: the narrowed Apache patent-clause scope and the merged character on page~4 of the GPL comic (Figure~\ref{fig:audit-render}a). Apache~Q8 asked about suing the author rather than testing the ``against any entity'' scope, so neither error made a quiz answer key wrong. However, readers could still form an overly narrow mental model of the source text unless they verify the linked source clause. Higher quiz scores also do not imply error-free comprehension, just as expert ratings of 3 or 4 still allow minor errors (Appendix~\ref{app:rubric}); for example, an expert-evaluation \sys comic on mechanical locks calls pneumatic clamping ``less precise, slower'' on one page and ``Precise and fast'' on the next (Figure~\ref{fig:audit-lock} in Appendix~\ref{app:audit}). In the expert evaluation, \sys's higher total error count reflects 14 minor render errors (e.g., printed entity IDs) alongside fewer severe errors (10 vs.\ 19), and audited error count did not correlate with Information Fidelity (Spearman's $\rho = 0.170$), likely because holistic ratings reflect severe distortions rather than render errors.}

\section{Discussion}
This section discusses implications for learning initiation, reader trust, and multi-stage visual design, along with current limitations.

\subsection{Overcoming the Learning Initiation Barrier}

A persistent blind spot in the design of many educational technologies is the assumption of an intrinsically motivated learner. Most tools focus on optimizing the learning experience after a user has chosen to engage, failing to address the fundamental friction of task initiation. Furthermore, formal user studies inherently suffer from an initiation bias: participants are instructed (and compensated) to engage with the material, which artificially bypasses the real-world reluctance users experience when confronted with dense, intimidating documents.

Our approach directly addresses this motivation deficit. As observed in our formative research, when explanatory comics are disseminated across online platforms, they organically attract readers. By packaging dense expository text into an approachable, narrative-driven visual format, \sys explores a paradigm that transforms a daunting reading task into an engaging experience. Ultimately, this approach facilitates incidental learning—a process in which readers naturally acquire complex knowledge through the enjoyment of a comic rather than through forced, intentional study~\cite{Mubarok2023Incidental}. 

\subsection{Trust Dilemmas in Educational Contexts}\label{sec:trust}

\revise{Fluent explanations and accompanying visuals can inflate judgments of truth and of one's own learning without corresponding gains~\cite{newman2012nonprobative, rozenblit2002misunderstood}: in the user study, participants rated \sys's LLM-generated comics as more accurate than the verbatim license (Q3: $M_{expo}=5.88$ vs. $M_{base}=4.75$, $p=.014$) despite audited errors (Section~\ref{sec:audit}).} \revise{Although \sys lets readers check each visual element against its source sentences, this helps only if readers actively check, and only if the source text itself is trustworthy.} However, in real-world scenarios, source materials—such as unverified social media posts, biased news articles, or flawed historical summaries—can often contain misinformation or subjective narratives.

This raises a broader open question for visual storytelling. If our design space is adapted for open-ended comic creation, this inherent human trust becomes problematic, because compelling visuals can make LLM hallucinations or false narratives even more persuasive. 
Therefore, transitioning from text-grounded generation (visualizing provided, verifiable documents) to free creation (LLMs autonomously inventing stories) will inevitably require further fact-checking mechanisms to ensure information accuracy.

\subsection{From Black-Box Generation to Multi-Stage Cognitive Design}
Current end-to-end models often fail on interpretive tasks by treating comic generation as black-box text-to-image translation with minimal user agency. \sys instead frames it as a multi-stage cognitive design problem—decoupling \textit{what} to explain from \textit{how} to show it, via global metaphor consistency and structured scripts—establishing a paradigm for future explanatory AI.

However, while \sys provides strong global coherence, it does not yet support fine-grained, localized modifications. \revise{Its redraw function regenerates a whole page from the user's instruction while keeping the entity ledger fixed.} If users or domain experts need to adjust a character’s expression or swap a single visual metaphor, the current system cannot accommodate these micro-edits without risking structural disruption. Future work should refine this function to support finer granularity (\revise{e.g., mask-conditioned single-panel regeneration or reactive re-rendering of only panels citing an edited ledger ID}), granting users greater local controllability and, consequently, fostering deeper trust in human-AI co-creation workflows.

\subsection{Limitations}\label{sec:limitations}
Finally, we acknowledge several limitations in our methodology and system design. \sys depends on the capabilities and unpredictable behavior of the underlying LLMs and image models. Its end-to-end latency of nearly two minutes suits reading preparation but not fluid real-time interaction; streaming generation or optimized local models could reduce it.
\revise{The user study is limited by a small sample ($N=16$). It compares two complete interfaces that also differ in reading time, so it does not isolate the contribution of the comics. The quiz included two-option items, some implausible distractors that were easy to eliminate, and no pre-test; prior familiarity was only self-reported. Subjective ratings are likely inflated by demand characteristics~\cite{dell2012yours}.}

\revise{\sys adapts only visual style and persona rather than tailoring content to prior knowledge; it lacks separate conditional-rule modeling, relies on a heuristic chunking threshold ($\tau_c = 3$), leaves entity-ledger metaphors unvalidated, and derives style from user input rather than from the source's typography, layout, and illustrations. The expert evaluation and the user study covered only software licenses, a mechanical text, and a first-aid text; long multi-step processes (e.g., glycolysis) remain untested, and condensing them may merge intermediate steps that readers must recover from the source. Furthermore, our audit (Section~\ref{sec:audit}) separates \textit{traceability} from \textit{content fidelity}: despite reliable links, rendered comics contained occasional errors. Future work should render text programmatically (e.g., SVG overlays) to eliminate text artifacts and integrate natural-language-inference verifiers to flag contradictions or narrowed scope before display.}

\section{Conclusion and Future Work}
Comprehending expository texts remains challenging, and monolithic text-to-image AI often yields superficial or misleading visual explanations. We introduce a design space that decouples logical extraction from visual mapping, instantiated in \sys: a multi-agent system that generates interactive, source-linked comics. \revise{In a user study, \sys's reading interface lowered perceived workload on most subscales and improved quiz performance compared to a text-and-chat baseline, and participants reported that source-linked hotspots helped them verify the underlying clauses.} This work moves AI-assisted reading from passive summaries toward structured, interactive sensemaking. Future work should add automatic checks of rendered content, support editing individual panels, and adapt explanations to readers' prior knowledge.

\begin{acks}
This project is supported by the Ministry of Education, Singapore, under its Academic Research Fund Tier 1 (NTU Tier 1, RG104/25), and by the NTU Start Up Grant awarded to Yong Wang. Any opinions, findings and conclusions or recommendations expressed in this material are those of the author(s) and do not reflect the views of the Ministry of Education, Singapore.
\end{acks}

\clearpage

\bibliographystyle{ACM-Reference-Format}
\bibliography{reference}

\appendix
\section{Appendix}
\label{appendix:user_data}

This section provides a detailed disclosure of the participants' backgrounds and their performance across the experimental conditions. Table \ref{tab:user_info_en} summarizes demographic information, including gender and major, alongside their scores for the GPL and Apache protocol tasks.

\begin{table*}[htbp]
\centering
\footnotesize 
\setlength{\tabcolsep}{4pt} 
\caption{User Study Information Disclosure}
\label{tab:user_info_en}
\begin{tabular}{clclclclcl}
\toprule
Gender & Age & Major & Occupation & First Task & B Score & B Topic & O Score & O Topic \\
\midrule
O & 22 & Physics & Master's Student & O & 70 & GPL & 80 & Apache \\
M & 31 & CS & PhD Student & O & 80 & Apache & 60 & GPL \\
F & 28 & Education & Teacher & B & 30 & Apache & 50 & GPL \\
F & 22 & Management Science & Supply Chain & B & 90 & GPL & 80 & Apache \\
F & 30 & Education & Teacher & O & 80 & GPL & 80 & Apache \\
M & 31 & CS & PhD Student & O & 50 & Apache & 100 & GPL \\
M & 22 & Mechanical Eng. & PhD Student & B & 90 & Apache & 90 & GPL \\
M & 23 & Mathematics & Master's Student & B & 70 & GPL & 90 & Apache \\
M & 24 & Data Science & Master's Student & O & 50 & GPL & 100 & Apache \\
F & 26 & Philosophy & PhD Student & O & 90 & Apache & 100 & GPL \\
M & 23 & CS & Master's Student & B & 70 & Apache & 90 & GPL \\
F & 26 & Education & Teacher & B & 90 & GPL & 90 & Apache \\
M & 24 & CS & Master's Student & O & 50 & GPL & 90 & Apache \\
F & 28 & Marketing & Operations & O & 50 & Apache & 90 & GPL \\
F & 24 & Health & Master's Student & B & 50 & Apache & 80 & GPL \\
F & 23 & CS & Master's Student & B & 80 & GPL & 90 & Apache \\
\bottomrule
\end{tabular}
\end{table*}

\subsection{Reading Comprehension Quiz: Apache License 2.0}\label{app:quiz}
To assess participants' understanding of the complex legal logic, a 10-question multiple-choice quiz was administered after the reading task. The correct answers are indicated with \textbf{[Correct]}.

\revise{For the quiz, one author with a background in software engineering wrote ten multiple-choice items for each license, from the excerpt participants read: 5 factual items and 5 scenario-based application items. Distractors reflected common misconceptions about licenses, such as that commercial use is prohibited or that all derivative works must be open-sourced. A second author checked every item and answer key against the license text before the study, and disagreements were resolved by discussion. Neither author was involved in developing \sys's generation pipeline, and the items were written from the license text alone, without reference to the generated comics. Every item can be answered from the excerpt (Table~\ref{tab:item-map}). Each quiz has five two-option and five three-option items, so the expected score from guessing is about 42\%.}

\begin{enumerate}
    \item According to the Apache 2.0 License, can you use the licensed code for commercial profit?
    \begin{itemize}
        \item[A.] No, it is restricted to academic and personal use only.
        \item[B.] Yes, without any restrictions.
        \item[C.] Yes, but you must comply with the distribution and notice conditions specified in the license. \textbf{[Correct]}
    \end{itemize}

    \item If you distribute a project containing Apache 2.0 code, how should you handle the original author's copyright notices?
    \begin{itemize}
        \item[A.] You can delete them and replace them with your own name.
        \item[B.] You must retain the original copyright notices intact. \textbf{[Correct]}
        \item[C.] You only need to keep them in the source code; compiled software does not require them.
    \end{itemize}

    \item Does the Apache 2.0 License automatically grant you the right to use the original author's trademarks (trade names, logos) to promote your own product?
    \begin{itemize}
        \item[A.] Yes, it is automatically granted.
        \item[B.] No, the license explicitly does not grant trademark rights. \textbf{[Correct]}
    \end{itemize}

    \item If a text file named \texttt{NOTICE} exists in the root directory of the original project, what must you do when distributing derivative works?
    \begin{itemize}
        \item[A.] You can ignore it; the license does not require keeping the code exactly as is.
        \item[B.] You must include a copy of the \texttt{NOTICE} file in your distributed work (e.g., within the source code, documentation, or user interface). \textbf{[Correct]}
    \end{itemize}

    \item What is the essence of the ``Patent Grant'' clause in the Apache 2.0 License?
    \begin{itemize}
        \item[A.] The original author grants you a perpetual, royalty-free right to use their relevant patents. \textbf{[Correct]}
        \item[B.] You must apply for a patent license from the original author before using the software.
        \item[C.] Open-source software is not protected by patent laws.
    \end{itemize}

    \item Alice modified several source files in the original project. What additional obligation must she fulfill when distributing the modifications?
    \begin{itemize}
        \item[A.] She must open-source the entire project.
        \item[B.] She must include prominent notices stating that the files were modified. \textbf{[Correct]}
        \item[C.] She must pay a modification fee to the original author.
    \end{itemize}

    \item Bob wrote highly commercially valuable closed-source software using an Apache 2.0 codebase and sells it for \$99. He refuses to publish his own business logic code. Did Bob violate the license?
    \begin{itemize}
        \item[A.] Yes, the Apache License requires all derivative works to be open-sourced.
        \item[B.] No, the Apache License permits closed-source commercial distribution. \textbf{[Correct]}
    \end{itemize}

    \item Geek Corp used Alice's open-source Apache 2.0 project. Later, Geek Corp proactively sued Alice, claiming her open-source project infringes on one of Geek Corp's own software patents. What happens to Geek Corp's Apache 2.0 license in this scenario?
    \begin{itemize}
        \item[A.] Nothing happens; it remains unaffected.
        \item[B.] Geek Corp gains all patent rights to the project.
        \item[C.] Any patent licenses granted to Geek Corp under this project will terminate automatically immediately (Patent Retaliation/Defense clause). \textbf{[Correct]}
    \end{itemize}

    \item Bob used an Apache 2.0 cryptographic library. A vulnerability in the library caused a data breach in Bob's company, resulting in millions in losses. Can Bob sue the open-source author for damages based on the license?
    \begin{itemize}
        \item[A.] No, the license includes a limitation of liability and no warranty clause. \textbf{[Correct]}
        \item[B.] Yes, the author must be held responsible for code vulnerabilities.
    \end{itemize}

    \item Charlie compiled an Apache 2.0 project into a binary executable (\texttt{.exe}) and sent it to clients without providing the source code. He only included the license and a copy of the \texttt{NOTICE} file in the software's ``About'' page. Is this legal?
    \begin{itemize}
        \item[A.] Yes, Apache 2.0 does not explicitly require providing the source code. \textbf{[Correct]}
        \item[B.] No, he must simultaneously provide the source code.
    \end{itemize}
\end{enumerate}

\subsection{Reading Comprehension Quiz: GNU General Public License v3 (GPLv3)}
Similar to the Apache task, participants answered a 10-question quiz after reading the GPLv3 excerpts. The correct answers are indicated with \textbf{[Correct]}.

\begin{enumerate}
    \item According to the GPLv3, can you use the code for commercial profit?
    \begin{itemize}
        \item[A.] No, it is restricted to free use within the open-source community.
        \item[B.] Yes, without any restrictions.
        \item[C.] Yes, but you must comply with the open-source and distribution conditions. \textbf{[Correct]}
    \end{itemize}

    \item If you distribute a project containing GPLv3 code, how should you handle the original author's copyright notices?
    \begin{itemize}
        \item[A.] You must retain the original copyright notices intact. \textbf{[Correct]}
        \item[B.] You can delete the original author's name if you made substantial modifications.
        \item[C.] You only need to keep the license itself, not the copyright notices.
    \end{itemize}

    \item When you convey (distribute) a compiled executable program of GPLv3 software to others, what must generally accompany it?
    \begin{itemize}
        \item[A.] A letter of acknowledgment.
        \item[B.] The complete, machine-readable Corresponding Source code. \textbf{[Correct]}
        \item[C.] A commercial invoice complying with international standards.
    \end{itemize}

    \item If you modify and run GPLv3 software entirely internally on your company's servers without external distribution or user downloads, are you forced to publish your source code?
    \begin{itemize}
        \item[A.] Yes, any modification mandates making the code public.
        \item[B.] No, internal use does not trigger GPLv3's mandatory open-source conditions for conveying. \textbf{[Correct]}
    \end{itemize}

    \item What is the primary purpose of the patent clauses in GPLv3?
    \begin{itemize}
        \item[A.] To prevent large entities from using software patents to sue downstream users, thereby safeguarding software freedom. \textbf{[Correct]}
        \item[B.] To help developers apply for national patents.
        \item[C.] To force all users to own patents.
    \end{itemize}

    \item Alice linked a GPLv3 codebase into her own closed-source project and is preparing to release the complete software to the public. What license must the project adopt?
    \begin{itemize}
        \item[A.] It can remain closed-source; she just needs to declare the use of GPL code.
        \item[B.] The entire combined project must be open-sourced under the GPLv3 (due to its Copyleft/viral nature). \textbf{[Correct]}
        \item[C.] It can adopt any other open-source license.
    \end{itemize}

    \item Alice wrote a highly commercially valuable software application using a GPLv3 codebase and sells the binary installation package for \$99. She refuses to provide buyers with the source code for her custom business logic. Did Alice violate the license?
    \begin{itemize}
        \item[A.] Yes, she must provide the complete source code of the entire project to the recipients. \textbf{[Correct]}
        \item[B.] No, GPL allows commercial sales and does not interfere with the code she wrote herself.
    \end{itemize}

    \item Hardware manufacturer Dami Corp modified the GPLv3 Linux kernel and installed it in the routers they sell. However, they locked the system via hardware encryption, preventing users from compiling and flashing their own modified versions even if they have the source code. Did Dami Corp violate the GPLv3 terms?
    \begin{itemize}
        \item[A.] No, hardware is not governed by software licenses.
        \item[B.] Yes, they must provide the Installation Information (User Product keys) to allow users to run modified versions (Anti-Tivoization clause). \textbf{[Correct]}
    \end{itemize}

    \item Bob used a GPLv3 cryptographic library. A vulnerability in the library caused a data breach in Bob's company, resulting in millions in losses. Can Bob sue the author for damages based on the license?
    \begin{itemize}
        \item[A.] No, the license states there is no warranty and explicitly disclaims liability. \textbf{[Correct]}
        \item[B.] Yes, open-source authors must be held responsible for critical bugs.
    \end{itemize}

    \item Charlie deployed a modified GPLv3 image processing software on a cloud server as a SaaS (Software as a Service). Users call it via a browser and only see the web results; they cannot download the backend program. Under standard GPLv3, must Charlie open-source the backend?
    \begin{itemize}
        \item[A.] Yes, he must make it public.
        \item[B.] No, because interacting over a computer network does not constitute ``conveying'' a copy under the standard GPLv3 definitions. \textbf{[Correct]}
    \end{itemize}
\end{enumerate}

\revise{Table~\ref{tab:item-map} maps each quiz item to the license clauses that answer it. Because both conditions presented the same excerpt, which contains every listed clause, each item could be answered from the source text in either condition.}

\begin{table}[t]
\centering\small
\caption{\revise{Quiz items and the license clauses that answer them. Both conditions presented the same excerpt (Apache~2.0: Sections~1--9; GPLv3: Sections~0--2, 4--6, 11, and 16), which contains every clause listed, so each item could be answered from the source text in either condition. $^\dagger$Apache Q2 is keyed as B; option C (notices need to be kept only in the source code) is also defensible under \S4(c), which is how Q10 is keyed. None of the 16 participants chose C, so accepting it would not change any score. }}
\label{tab:item-map}
\begin{tabular}{@{}r l l l l@{}}
\toprule
 & \multicolumn{2}{c}{Apache~2.0} & \multicolumn{2}{c}{GPLv3} \\
\cmidrule(lr){2-3}\cmidrule(l){4-5}
Q & Topic & Clause(s) & Topic & Clause(s) \\
\midrule
1 & Commercial use & \S2, \S4 & Commercial use & \S4 \\
2 & Copyright notices$^\dagger$ & \S4(c) & Copyright notices & \S4, \S5 \\
3 & Trademarks & \S6 & Conveying a binary & \S6, \S1 \\
4 & NOTICE file & \S4(d) & Internal use only & \S2 \\
5 & Patent grant & \S3 & Purpose of patent clauses & \S11 \\
6 & Notices on modified files & \S4(b) & Linking into a closed project & \S5(c) \\
7 & Closed-source sale & \S4 & Selling a binary without source & \S6, \S5(c) \\
8 & Patent-litigation termination & \S3 & Locked hardware (anti-tivoization) & \S6 \\
9 & Liability for a vulnerability & \S8 & Liability for a vulnerability & \S16 \\
10 & Binary without source & \S4, \S4(a), \S4(d) & Network use (SaaS) & \S0 \\
\bottomrule
\end{tabular}
\end{table}

\subsection{Expert Evaluation Rubric for Generated Comics}
\label{app:rubric}
\revise{The three external experts included a PhD student in data visualization, a postdoctoral researcher in data visualization, and a PhD student in education. All three experts had at least three years of experience in their respective fields and were familiar with the content of the three original texts. They were paid \$12 per hour for the expert evaluation, which was approved by our university's IRB with informed consent.}

To systematically assess the quality of the generated visual explanations, we developed a 4-dimension expert evaluation rubric. Evaluators rated the generated comics on a 5-point Likert scale (1 = Fatal, 5 = Excellent) based on the following criteria:

\subsubsection{Dimension 1: Information Fidelity}
\textbf{Goal:} Assess whether the generated visual content and text accurately convey the core mechanisms and facts of the source text, and whether there are omissions or ``AI hallucinations.''
\begin{itemize}
    \item \textbf{1 (Fatal):} Severe distortion. Contains fundamental factual errors or fatal hallucinations, conveying logic completely contradictory to the original text.
    \item \textbf{2 (Poor):} Major flaws. Omits critical causal steps or core mechanisms, leading the reader to build an incorrect knowledge framework.
    \item \textbf{3 (Acceptable):} Barely passes. Covers main concepts but contains noticeable omissions of detail or minor visual hallucinations (e.g., incorrect background elements). Somewhat distracting but not entirely misleading.
    \item \textbf{4 (Good):} Good fidelity. Accurately represents the vast majority of core logic and entity relationships, with only a few negligible visual deviations.
    \item \textbf{5 (Excellent):} Perfect fidelity. Precisely and losslessly conveys all key information and mechanisms from the original text without any factual deviations or hallucinations.
\end{itemize}

\subsubsection{Dimension 2: Narrative Pacing \& Modality Allocation}
\textbf{Goal:} Evaluate the rationality of panel segmentation, the balance of text-image modality allocation (what to draw vs. what to write), and the absence of ``walls of text'' or meaningless filler panels.
\begin{itemize}
    \item \textbf{1 (Fatal):} Complete breakdown of pacing. Features severely overcrowded ``walls of text'' or entirely illogical transitions between panels.
    \item \textbf{2 (Poor):} Messy pacing with highly uneven information density. Large logical leaps (broken causal logic) between panels make reading extremely difficult.
    \item \textbf{3 (Acceptable):} The narrative flows, but obvious pacing issues exist (e.g., suboptimal text-image allocation, overly prolonged or cramped steps). Readers must pause to mentally connect the logic.
    \item \textbf{4 (Good):} Well-coordinated text-image ratio and generally natural panel transitions. Only isolated panels feel slightly redundant or overly dense.
    \item \textbf{5 (Excellent):} Perfect pacing. Highly precise modality allocation (images handle visual explanation while text provides precise supplementary aid). Information chunking is exceptionally smooth, akin to professional educational comics.
\end{itemize}

\subsubsection{Dimension 3: Metaphor Appropriateness}
\textbf{Goal:} Assess whether the visual analogies generated for abstract concepts (e.g., attention mechanisms, philosophical concepts) are intuitive, appropriate, and globally consistent.
\begin{itemize}
    \item \textbf{1 (Fatal):} Metaphor disaster. Uses absurd or entirely unrelated analogies, or exhibits severe ``metaphor drift'' (the same concept is drawn completely differently across panels), causing a collapse in understanding.
    \item \textbf{2 (Poor):} Forced metaphors. Visual analogies are far-fetched or ambiguous, increasing rather than reducing cognitive load.
    \item \textbf{3 (Acceptable):} Employs somewhat mediocre or generic metaphors. Generally conveys the concepts, but exhibits minor inconsistencies or suboptimal mappings in a few panels.
    \item \textbf{4 (Good):} Visual metaphors are intuitive and appropriate. Maintains good global consistency, effectively aiding the materialization of abstract concepts.
    \item \textbf{5 (Excellent):} Clever, exquisite, and highly consistent globally. Extremely naturally maps obscure and highly abstract logic to everyday visual experiences.
\end{itemize}

\subsubsection{Dimension 4: Pedagogical Effectiveness}
\textbf{Goal:} Comprehensively evaluate the value of the comic as a standalone educational material, its ability to lower cognitive barriers, and its effectiveness in helping readers truly understand complex mechanisms.
\begin{itemize}
    \item \textbf{1 (Fatal):} Zero pedagogical value. Fails completely as an explanatory material; effectively worse than simply reading the dry original text.
    \item \textbf{2 (Poor):} Very low value. Provides only superficial visual stimulation. Readers remain confused and must return to the original text to grasp core mechanisms.
    \item \textbf{3 (Acceptable):} Possesses basic value as a content summary or introductory ``trailer.'' Helps readers form an initial impression but struggles to deeply explain complex mechanisms.
    \item \textbf{4 (Good):} High pedagogical value. Serves as a competent standalone educational material. Clearly and effectively explains complex mechanisms, significantly lowering the reading barrier.
    \item \textbf{5 (Excellent):} Exceptional pedagogical material. Engaging and highly explanatory. Perfectly translates dense text into a low-barrier, highly immersive deep learning experience that experts would readily use in actual teaching.
\end{itemize}

\subsection{System Specifications, Source Provenance, and Multi-Agent Orchestration}
\label{sec:appendix_implementation}

This subsection outlines the execution parameters, data structures, source-provenance metadata, and algorithmic pacing protocols governing the \sys\ multi-agent pipeline.

\subsubsection{Entity Ledger Extraction Agent}
Before any panels are planned, an entity extraction agent converts the source text into the immutable \textit{Global Entity Ledger}. The agent assigns each entity one of three mapping categories: literal for concrete referents, metonymic for structural categories, and metaphorical mapping for abstract mechanisms. As shown in Listing~\ref{lst:entity_agent}, its output fixes an ultra-specific visual descriptor and the visual features that no later generation stage may alter. The selected visual style preset conditions the appearance of the descriptors without changing their semantic mapping.

\begin{lstlisting}[caption={Prompt specification for the entity ledger extraction agent.}, label={lst:entity_agent}, basicstyle=\ttfamily\scriptsize, frame=single, breaklines=true, breakatwhitespace=true, columns=fullflexible]
[System Role]
You are an expert instructional designer and cognitive metaphor architect. Analyze the provided expository text and extract core entities into an immutable Global Entity Ledger to maintain visual and conceptual consistency across comic panels.

[Instructions]
1. Identify core operational entities, actors, and mechanisms.
2. Assign each entity a role_type (ActiveAgent, PassiveArtifact, or ContextStage) and a mapping type: Literal (concrete referent), Metonymic (structural category), or Metaphorical Mapping (abstract logic grounded in an intuitive everyday visual concept). For non-literal mappings, record target_concept, source_object, structural_correspondence, and scope_boundary.
3. Specify one precise, invariant visual_descriptor for each entity.
4. Define invariance_constraints: visual features that downstream generation agents cannot alter (e.g., color, geometry, or material).

[Context]
Visual Style Preset: {{STYLE_PRESET}}
Source Text: {{SOURCE_TEXT}}

[Output]
Return only a JSON array of entity objects conforming to the ledger schema.
\end{lstlisting}

\subsubsection{Shared State Schema and Constraint Injection}
To prevent metaphor drift across parallel visual generation threads, \sys\ instantiates an immutable \textit{Global Entity Ledger} before script generation. During initialization, the system selects one visual metaphor for each entity that requires a non-literal representation and records its target concept, source object, structural correspondence, and visual descriptor. As detailed in Listing~\ref{lst:shared_state}, a panel-planning agent may decide whether an entity is needed in a panel, but it cannot select or revise that entity's metaphor. Whenever the entity is selected, the prompt builder retrieves the locked ledger entry and injects the same mapping and descriptor verbatim into the image prompt.

\begin{lstlisting}[caption={Specification of the Shared Entity State Schema.}, label={lst:shared_state}, basicstyle=\ttfamily\scriptsize, frame=single, breaklines=true, breakatwhitespace=true, columns=fullflexible]
{
  "entity_id": "ent_firewall_01",
  "role_type": "ActiveAgent",
  "metaphor_category": "Metaphorical Mapping",
  "visual_descriptor": "A humanoid security sentinel clad in translucent cobalt cyber-armor, holding an illuminated hexagonal energy shield with cyan grid line patterns",
  "metaphor_mapping": {
    "mapping_id": "map_firewall_sentinel",
    "target_concept": "network firewall",
    "source_object": "security sentinel with a hexagonal energy shield",
    "structural_correspondence": "both filter incoming access and block unauthorized entry",
    "fixed_at_initialization": true
  },
  "scope_boundary": "NetworkPerimeter",
  "invariance_constraints": [
    "lock_cobalt_cyber_armor_and_hexagonal_shield_geometry",
    "forbid_transformation_to_physical_wall_or_moat"
  ],
  "panel_reuse_policy": {
    "inject_locked_fields": ["visual_descriptor", "metaphor_mapping"],
    "injection_mode": "verbatim",
    "allow_remapping": false
  }
}
\end{lstlisting}

Thus, the model retains control over whether an object appears in a particular panel, while the object retains a single, fixed visual meaning whenever it appears. This retrieval-and-injection operation is represented by \textsc{FetchVerbatimDescriptor} in Algorithm~\ref{alg:pacing_protocol}: the prompt builder reuses the ledger's locked descriptor and mapping whenever that entity is selected.

\subsubsection{Storyboard Agent and Panel Specifications}
The storyboard agent receives the source text and the complete Global Entity Ledger, then returns only a sequential JSON array of panel specifications. It applies the same cognitive chunking rule formalized in Algorithm~\ref{alg:pacing_protocol}: causal or procedural chains with at most three steps are split into micro-panels, whereas longer chains and background relations are condensed into macro panels. To match the panel script illustrated in Figure~\ref{fig:flow}, each specification records its instructional \texttt{intent}, selected \texttt{entities}, dynamic visual \texttt{prompt}, and source-sentence \texttt{mapping}; the agent does not alter entity designs supplied by the ledger (Listing~\ref{lst:storyboard_agent}).

\begin{lstlisting}[caption={Prompt specification and output schema for the storyboard agent.}, label={lst:storyboard_agent}, basicstyle=\ttfamily\scriptsize, frame=single, breaklines=true, breakatwhitespace=true, columns=fullflexible]
[System Role]
You are a comic storyboard screenwriter specializing in science communication and educational pacing. Segment complex expository text into a sequential narrative script according to cognitive chunking rules.

[Pacing Rules]
- Capacity threshold (tau_c = 3): a procedural or causal chain of at most 3 steps must be split into micro-panels.
- Long chains or background relations (> 3 steps) must be condensed into one macro-summary panel showing global state transitions.
- Visual actions carry the mechanism; captions or bubbles contain only critical dialogue or concise takeaways. Do not generate text walls.

[Inputs]
Global Entity Ledger: {{GLOBAL_ENTITY_LEDGER_JSON}}
Source Text: {{SOURCE_TEXT}}

[Output]
Return only a JSON array of panel specifications:
[{"panel_id": "P1",
  "title": "concise panel heading",
  "intent": "pedagogical goal",
  "relation_type": "Sequential | Causal | Definitional",
  "pacing": "Fine | Compressed",
  "entities": ["E1", "E2"],
  "prompt": "dynamic composition without altering entity designs",
  "mapping": ["original source sentence"]}]
\end{lstlisting}

\subsubsection{Deterministic Image-Prompt Assembly}
For each panel $P_j$, the image-generation prompt is assembled deterministically from the style preset, the panel's dynamic scene description, and the ledger entries selected by the storyboard agent:
\[
\mathrm{Prompt}(P_j) = \mathcal{S}_{\mathrm{style}} \oplus \mathcal{C}_{\mathrm{scene}}(P_j) \oplus \left( \bigoplus_{e \in \mathcal{E}(P_j)} \mathcal{D}(e) \right) \oplus \mathcal{R}_{\mathrm{neg\_invariance}}.
\]
Here, $\mathcal{S}_{\mathrm{style}}$ is the user-selected global style prefix (e.g., ``Minimalist vector flat-color comic style''), and $\mathcal{C}_{\mathrm{scene}}(P_j)$ is the current panel's dynamic action and composition from \texttt{prompt}. $\mathcal{E}(P_j)$ denotes the set of entity identifiers selected for $P_j$, and $\mathcal{D}(e)$ is that entity's \texttt{visual\_descriptor}, concatenated verbatim. Finally, $\mathcal{R}_{\mathrm{neg\_invariance}}$ collects the selected entities' locked visual features and negative exclusion constraints. Thus, the scene can change from panel to panel, but any reused object is rendered with the same semantic metaphor and invariant visual identity.

\subsubsection{Source Provenance in the Panel Script}
To establish bidirectional traceability between comic panels and the original document (Dimension 3), each panel script stores the source sentence or sentences used for that panel directly in its \texttt{mapping} field. The interface uses this stored provenance to link a visual element to its corresponding source text.

\subsubsection{Spatial Localization Metadata}
After image generation, a spatial localization stage returns normalized hotspot metadata for each entity rendered in a panel. The coordinates are expressed relative to the panel canvas, with \texttt{center\_point} as $(x,y)$ and \texttt{bounding\_box} as $(x_{min},y_{min},x_{max},y_{max})$. Each \texttt{metaphor\_explanation} is derived from the entity's locked ledger mapping and the panel's stored source-sentence mapping, rather than newly invented for the rendered image. This metadata supports the element-level traceability interaction in the interface.

\begin{lstlisting}[caption={Spatial localization output schema for an annotated page.}, label={lst:spatial_localization}, basicstyle=\ttfamily\scriptsize, frame=single, breaklines=true, breakatwhitespace=true, columns=fullflexible]
{
  "page_id": {{PAGE_ID}},
  "hotspots": [
    {
      "hotspot_id": 1,
      "panel_id": {{PANEL_ID}},
      "entity_id": "ent_id",
      "display_label": "e.g., Patent Shield",
      "center_point": [0.30, 0.45],
      "bounding_box": [0.22, 0.25, 0.38, 0.65],
      "linked_sentences": ["S1"],
      "metaphor_explanation": "The glowing shield illustrates the patent retaliation clause, protecting users against legal actions."
    }
  ]
}
\end{lstlisting}

\subsubsection{Pacing and Cognitive Chunking Algorithm (Rule R1)}
Algorithm~\ref{alg:pacing_protocol} specifies the decision logic governing narrative pacing and cognitive chunking (Dimension 4). Short, sequential or causal chains are represented as step-level panels; long chains and contextual relations are condensed into a macro panel. Every input chain therefore produces at least one ordered, source-grounded panel script. \revise{In Algorithm~\ref{alg:pacing_protocol}, graph extraction, chain decomposition, panel synthesis, and validate-and-repair are LLM calls, whereas threshold branching ($L_k \le \tau_c$), verbatim ledger lookup, and prompt concatenation are deterministic operations (Figure~\ref{fig:flow}). We set $\tau_c = 3$ as a design heuristic grounded in working-memory chunking limits~\cite{mayer2005cognitive} and compact page layouts, so a single short mechanism can be followed within a few panels without causing panel explosion. For longer procedural texts where step order matters such as the Heimlich maneuver discussed in Section~\ref{sec:techevaluation}, the algorithm compresses them into a macro summary panel. As noted in Section~\ref{sec:limitations}, this heuristic trades exhaustive detail for an overview and may omit intermediate steps or exceptions; readers must verify these against the linked source text.}

\begin{algorithm}[H]
\footnotesize
\caption{Multi-Agent Pacing and Chunking Protocol (Rule R1)}
\label{alg:pacing_protocol}
\begin{algorithmic}[1]
\Require Source text $\mathcal{T}$, entity state catalog $\mathcal{E}$, cognitive capacity threshold $\tau_c = 3$
\Ensure Ordered panel scripts $\mathcal{P} = [p_1, p_2, \dots, p_m]$ with source-provenance metadata
\State $\mathcal{G}_{\text{logic}} \leftarrow \Call{ExtractLogicalGraph}{\mathcal{T}, \mathcal{E}}$ \Comment{Rhetorical and causal chains}
\State $\mathcal{C} \leftarrow \Call{DecomposeChains}{\mathcal{G}_{\text{logic}}}$
\State $\mathcal{P} \leftarrow [\,]$

\For{each chain $c_k \in \mathcal{C}$ in source order}
    \State $L_k \leftarrow \Call{Length}{c_k}$
    \State $R_k \leftarrow \Call{GetRhetoricalRelation}{c_k}$
    
    \If{$R_k \in \{\text{Causal}, \text{Sequential}\} \land L_k \le \tau_c$} \Comment{Micro-level detailing}
        \For{each step $e_{k,j} \in c_k$ in source order}
            \State $desc \leftarrow \Call{FetchVerbatimDescriptor}{e_{k,j}, \mathcal{E}}$
            \State $p \leftarrow \Call{InstantiateMicroPanel}{e_{k,j}, desc, \text{pacing}=\text{"Fine"}}$
            \State $p.\text{mapping} \leftarrow \Call{SelectSourceSentences}{e_{k,j}, \mathcal{T}}$
            \State $\Call{Append}{\mathcal{P}, p}$
        \EndFor
    \Else \Comment{Long or contextual chain: macro-level abstraction}
        \State $summary\_state \leftarrow \Call{SynthesizeGlobalState}{c_k, \mathcal{E}}$
        \State $p_{macro} \leftarrow \Call{InstantiateMacroPanel}{summary\_state, \text{pacing}=\text{"Compressed"}}$
        \State $p_{macro}.\text{mapping} \leftarrow \Call{SelectSourceSentences}{c_k, \mathcal{T}}$
        \State $\Call{Append}{\mathcal{P}, p_{macro}}$
    \EndIf
\EndFor

\State $\mathcal{P} \leftarrow \Call{ValidateAndRepairGlobalCoherence}{\mathcal{P}, \mathcal{E}}$
\State \Return $\mathcal{P}$
\end{algorithmic}
\end{algorithm}

\subsubsection{System Walkthrough: Intermediate Representations}
\label{app:worked}
\revise{Listings~\ref{lst:worked_ledger}--\ref{lst:worked_hotspots} give the intermediate representations for the system walkthrough in Section~\ref{sec:worked-example}, page~2 of the Apache License~2.0 comic (\autoref{fig:system}-\icon{B}).}

\revise{\textbf{Source sentences and relation extraction.} $S_1$ is labeled definitional and condensed into one macro panel (compressed pacing): ``Subject to the terms and conditions of this License, each Contributor hereby grants to You a perpetual, worldwide, non-exclusive, no-charge, royalty-free, irrevocable (except as stated in this section) patent license to make, have made, use, offer to sell, sell, import, and otherwise transfer the Work, where such license applies only to those patent claims licensable by such Contributor that are necessarily infringed by their Contribution(s) alone or by combination of their Contribution(s) with the Work to which such Contribution(s) was submitted.'' $S_2$ is labeled causal; its chain has $L = 3 \le \tau_c = 3$ steps, so it is split into three micro panels (fine pacing): ``If You institute patent litigation against any entity (including a cross-claim or counterclaim in a lawsuit) alleging that the Work or a Contribution incorporated within the Work constitutes direct or contributory patent infringement, then any patent licenses granted to You under this License for that Work shall terminate as of the date such litigation is filed.''}

\revise{\textbf{Entity ledger.} Listing~\ref{lst:worked_ledger} shows the ledger entry for the patent shield (E4), following the schema in Listing~\ref{lst:shared_state}. The other entities on this page are E1 (Contributor; the Guide, D), E2 (You; the Learner, L), E3 (the Work; a machine tool with a golden gear), E5 (patent litigation; a LAWSUIT document), and E6 (the defensive termination trigger; a red alarm state and a red cross).}

\begin{lstlisting}[caption={Ledger entry for the patent shield (E4) in the system walkthrough.}, label={lst:worked_ledger}, basicstyle=\ttfamily\scriptsize, frame=single, breaklines=true, breakatwhitespace=true, columns=fullflexible]
{
  "entity_id": "E4",
  "role_type": "PassiveArtifact",
  "metaphor_category": "Metaphorical Mapping",
  "visual_descriptor": "A translucent cyan-blue spherical protective energy shield with a soft glowing rim enclosing the learner and the workshop machine",
  "metaphor_mapping": {
    "mapping_id": "map_patent_shield",
    "target_concept": "patent license",
    "source_object": "translucent cyan-blue spherical protective shield",
    "structural_correspondence": "both protect the holder from patent infringement claims while active and are withdrawn (shattered) upon filing patent litigation",
    "fixed_at_initialization": true
  },
  "scope_boundary": "LicensedWorkUsage",
  "invariance_constraints": [
    "lock_translucent_cyan_blue_spherical_shield_geometry",
    "forbid_transformation_to_metal_buckler_or_physical_wall"
  ],
  "panel_reuse_policy": {
    "inject_locked_fields": ["visual_descriptor", "metaphor_mapping"],
    "injection_mode": "verbatim",
    "allow_remapping": false
  }
}
\end{lstlisting}

\revise{\textbf{Panel specifications.} Listing~\ref{lst:worked_panels} shows the four panel specifications (schema in Listing~\ref{lst:storyboard_agent}). P1 covers $S_1$; P2--P4 cover the three causal steps of $S_2$. The speech bubble in P4 (``By suing the author\ldots'') narrows $S_2$, which applies to patent litigation against any entity; this error is discussed in Section~\ref{sec:audit}.}

\begin{lstlisting}[caption={Panel specifications for page~2 of the Apache License~2.0 comic.}, label={lst:worked_panels}, basicstyle=\ttfamily\scriptsize, frame=single, breaklines=true, breakatwhitespace=true, columns=fullflexible]
[
  {
    "panel_id": "P1",
    "title": "Patent Grant & Defensive Clause",
    "intent": "Introduce the perpetual, royalty-free patent license protecting the licensee's use of the Work (S1 macro summary).",
    "relation_type": "Definitional",
    "pacing": "Compressed",
    "entities": ["E1", "E2", "E3", "E4"],
    "prompt": "The Guide (E1) gestures reassuringly while holding an infinity-and-globe license card; The Learner (E2) operates the workshop machine (E3) safely inside the locked translucent cyan-blue spherical shield (E4). Speech bubble (D): 'Comes with a free patent shield, no need to worry about infringement from us.'",
    "mapping": [
      "S1: Subject to the terms and conditions of this License, each Contributor hereby grants to You a perpetual, worldwide, non-exclusive, no-charge, royalty-free, irrevocable (except as stated in this section) patent license to make, have made, use, offer to sell, sell, import, and otherwise transfer the Work..."
    ]
  },
  {
    "panel_id": "P2",
    "title": "Generating Malice",
    "intent": "Depict causal step 1 of S2: the licensee initiates patent litigation over the Work.",
    "relation_type": "Causal",
    "pacing": "Fine",
    "entities": ["E2", "E3", "E4", "E5"],
    "prompt": "The Learner (E2) wears a scheming expression and points at a 'LAWSUIT' document with a red lightning bolt (E5) while the workshop machine (E3) remains enclosed by the same translucent cyan-blue spherical shield (E4) on the right. Speech bubble (L): 'What if I use patents to sue you?'",
    "mapping": [
      "S2: If You institute patent litigation against any entity (including a cross-claim or counterclaim in a lawsuit) alleging that the Work or a Contribution incorporated within the Work constitutes direct or contributory patent infringement..."
    ]
  },
  {
    "panel_id": "P3",
    "title": "Triggers Defensive Mechanism",
    "intent": "Depict causal step 2 of S2: filing litigation immediately activates the defensive termination clause.",
    "relation_type": "Causal",
    "pacing": "Fine",
    "entities": ["E1", "E6"],
    "prompt": "Close-up of The Guide (E1) turning glowing red in alarm mode with a bold exclamation mark on its screen and radiating alert lines (E6), raising a hand in warning. Speech bubble: 'WARNING: Defensive Termination Clause triggered!'",
    "mapping": [
      "S2: ...then any patent licenses granted to You under this License for that Work shall terminate as of the date such litigation is filed."
    ]
  },
  {
    "panel_id": "P4",
    "title": "Shield Shattered",
    "intent": "Depict causal step 3 of S2: the granted patent license is revoked, shown as the shield shattering.",
    "relation_type": "Causal",
    "pacing": "Fine",
    "entities": ["E1", "E2", "E3", "E4", "E6"],
    "prompt": "A red X icon marks revocation in the top-left corner; the locked translucent cyan-blue spherical shield (E4) shatters into flying cyan shards around the workshop machine (E3) while The Learner (E2) reacts in shock and The Guide (E1) looks on. Speech bubble (D): 'By suing the author, your patent shield terminates instantly!'",
    "mapping": [
      "S2: ...then any patent licenses granted to You under this License for that Work shall terminate as of the date such litigation is filed."
    ]
  }
]
\end{lstlisting}

\revise{\textbf{Hotspots.} Listing~\ref{lst:worked_hotspots} shows two of the hotspots on the rendered page (schema in Listing~\ref{lst:spatial_localization}): the shield in P1, linked to $S_1$, and the shattered shield in P4, linked to $S_2$.}

\begin{lstlisting}[caption={Hotspot metadata for the patent shield on page~2 of the Apache License~2.0 comic.}, label={lst:worked_hotspots}, basicstyle=\ttfamily\scriptsize, frame=single, breaklines=true, breakatwhitespace=true, columns=fullflexible]
{
  "page_id": "apache_page_02",
  "hotspots": [
    {
      "hotspot_id": 2,
      "panel_id": "P1",
      "entity_id": "E4",
      "display_label": "Patent Shield (Grant)",
      "center_point": [0.40, 0.35],
      "bounding_box": [0.30, 0.24, 0.49, 0.47],
      "linked_sentences": ["S1"],
      "metaphor_explanation": "The translucent cyan-blue shield (E4) represents the perpetual, royalty-free patent license protecting the licensee's use of the Work."
    },
    {
      "hotspot_id": 5,
      "panel_id": "P4",
      "entity_id": "E4",
      "display_label": "Patent Shield (Terminated)",
      "center_point": [0.61, 0.74],
      "bounding_box": [0.54, 0.61, 0.74, 0.89],
      "linked_sentences": ["S2"],
      "metaphor_explanation": "The shattering cyan-blue shield (E4) shows that all patent licenses granted under Apache 2.0 terminate as of the date litigation is filed."
    }
  ]
}
\end{lstlisting}

\subsection{User Study}\label{app:userstudy}

\revise{Quiz scores (16 participants $\times$ 2 quizzes; 320 item responses) were compared with paired $t$-tests. To account for order and material, we regressed each participant's \sys-minus-baseline score on sequence (which condition came first) and on which license was read with \sys; the intercept estimates the condition effect, and the sequence coefficient estimates the condition-by-order interaction. NASA-TLX subscales and questionnaire items were compared with Wilcoxon signed-rank tests, with Holm correction within each family (six subscales; Q1--Q9); applying Holm correction across all 17 comparisons did not change any conclusion. We report mean differences with 95\% CIs and effect sizes ($d_z$ for $t$-tests; matched-pairs rank-biserial $r$ for Wilcoxon tests). T1--T5 were collected only after the \sys condition and are reported descriptively.}

\revise{Quiz scores averaged 85.00 ($SD = 13.66$) with \sys and 68.13 ($SD = 19.05$) with the baseline (difference 16.88, 95\% CI [5.75, 28.00], $t(15) = 3.23$, $p = .006$, $d_z = 0.81$). Reading time averaged 10.56 minutes with \sys and 6.44 minutes with the baseline (difference 4.13 minutes, 95\% CI [1.96, 6.29], $t(15) = 4.06$, $p = .001$, $d_z = 1.01$).}

\revise{In the regression of each participant's \sys-minus-baseline score on sequence and license (both effect-coded), the condition effect was 16.9 points (95\% CI [5.3, 28.5], $t(13) = 3.15$, $p = .008$). The condition-by-order interaction was not significant: the advantage was 22.5 points when \sys came first and 11.3 points when the baseline came first (difference 11.3, 95\% CI [$-11.9$, 34.4], $p = .31$). The license read with \sys did not affect the advantage ($-3.8$, 95\% CI [$-26.9$, 19.4], $p = .73$).}

\revise{This appendix reports the full statistics for the questionnaire and NASA-TLX comparisons in Section~\ref{sec:quant}. All tests are Wilcoxon signed-rank tests on 16 pairs, excluding zero differences; effect sizes are matched-pairs rank-biserial correlations with bootstrap 95\% CIs. The main text applies Holm correction within each family; Table~\ref{tab:holm17} shows that applying it across all 17 comparisons does not change any conclusion.}

\begin{table*}[t]
\centering
\small
\setlength{\tabcolsep}{4pt}
\caption{Subjective questionnaire items. Q1--Q9 were answered after both conditions; T1--T5 were answered after the \sys condition only. All items used a 7-point Likert scale (1 = strongly disagree; 7 = strongly agree). Q7 was reverse-coded.}
\label{tab:questionnaire}
\begin{tabular}{p{0.08\textwidth}p{0.22\textwidth}p{0.62\textwidth}}
\toprule
\textbf{Item} & \textbf{Construct} & \textbf{Statement} \\
\midrule
Q1 & Comprehension \& efficacy & I feel confident in my understanding of the core concepts presented in the complex text. \\
Q2 & Comprehension \& efficacy & The system effectively helped me clarify complex rules and logical conditions that were difficult to understand in the pure text. \\
Q3 & Trust \& traceability & I felt confident that the information I was reading, including visual information when present, was factually accurate and faithful to the original text. \\
Q4 & Trust \& traceability & I easily located the exact source text that explained the concepts I was unsure about. \\
Q5 & Engagement & I found the reading experience to be highly engaging. \\
Q6 & System usability & I think that I would like to use this system frequently for studying difficult materials in the future. \\
Q7 (R) & System usability & I found the system unnecessarily complex and hard to use. \\
Q8 & System usability & I thought the system and its logical rules were easy to follow. \\
Q9 & System usability & I would recommend this system to my peers or colleagues. \\
\midrule
T1 & Interactive tracing & The ability to interact with the visual panels to locate and read the exact corresponding source text helped me verify the information and resolve my confusion. \\
T2 & Visual-text transition & I found it easy to transition my attention between the original text and the visual explanations without losing my train of thought. \\
T3 & Visual metaphors & The visual metaphors (e.g., specific objects or scenes) accurately reflected the abstract logical relationships in the text. \\
T4 & Information pacing & The system presented the information at a suitable pace, effectively managing my cognitive load. \\
T5 & Persona-driven engagement & Having a customized character or avatar guide the explanation made the learning experience more engaging. \\
\bottomrule
\end{tabular}
\end{table*}

\begin{table}[h]
\centering\footnotesize
\setlength{\tabcolsep}{3pt}
\caption{\revise{Questionnaire items Q1--Q9 (wording in Table~\ref{tab:questionnaire}; 7-point scale). $\Delta$ = \sys{} $-$ Baseline. Q7 is shown in its original direction, so lower values and negative $\Delta$ and $r$ favor \sys{}; reverse scoring (8 $-$ rating) flips their signs without changing $p$. $n$: pairs with non-zero differences. $p_{H9}$: Holm-adjusted across Q1--Q9 (reported in the main text); $p_{H17}$: Holm-adjusted across all 17 comparisons.}}
\label{tab:likert-full}
\begin{tabular}{@{}lccccccccc@{}}
\toprule
Item & \sys{} $M$ ($SD$) & Baseline $M$ ($SD$) & $\Delta$ [95\% CI] & $W$ & $n$ & $r$ [95\% CI] & $p$ & $p_{H9}$ & $p_{H17}$ \\
\midrule
Q1 & 6.06 (0.77) & 3.31 (1.82) & 2.75 [1.61, 3.89] & 0.0 & 14 & 1.00 [1.00, 1.00] & $<$.001 & $<$.001 & .002 \\
Q2 & 6.38 (0.81) & 3.88 (1.93) & 2.50 [1.32, 3.68] & 0.0 & 14 & 1.00 [1.00, 1.00] & $<$.001 & $<$.001 & .002 \\
Q3 & 5.88 (0.96) & 4.75 (1.44) & 1.13 [0.28, 1.97] & 3.5 & 10 & .87 [.51, 1.00] & .014 & .014 & .027 \\
Q4 & 5.81 (0.83) & 2.50 (1.32) & 3.31 [2.49, 4.13] & 0.0 & 15 & 1.00 [1.00, 1.00] & $<$.001 & $<$.001 & $<$.001 \\
Q5 & 6.13 (0.89) & 2.19 (1.38) & 3.94 [3.08, 4.80] & 0.0 & 16 & 1.00 [1.00, 1.00] & $<$.001 & $<$.001 & $<$.001 \\
Q6 & 6.25 (1.06) & 4.06 (2.17) & 2.19 [0.98, 3.39] & 3.0 & 13 & .93 [.71, 1.00] & .001 & .004 & .010 \\
Q7 (R) & 1.56 (0.73) & 3.88 (2.25) & $-$2.31 [$-$3.66, $-$0.97] & 0.0 & 11 & $-$1.00 [$-$1.00, $-$1.00] & $<$.001 & .004 & .009 \\
Q8 & 6.44 (0.73) & 4.19 (2.14) & 2.25 [1.03, 3.47] & 0.0 & 10 & 1.00 [1.00, 1.00] & .002 & .004 & .010 \\
Q9 & 6.38 (0.81) & 3.50 (2.19) & 2.88 [1.66, 4.09] & 0.0 & 14 & 1.00 [1.00, 1.00] & $<$.001 & $<$.001 & .002 \\
\bottomrule
\end{tabular}
\end{table}

\begin{table}[t]
\centering\small
\caption{NASA-TLX ratings (16 pairs; subscales on a [0--20] scale, higher = more workload). $r$: matched-pairs rank-biserial correlation; $p$: Holm-adjusted across the six subscales. Raw TLX is the unweighted mean of the six subscales rescaled to 0--100, added during revision as an exploratory overall measure (paired $t$-test).}
\label{tab:tlx}
\begin{tabular}{@{}lccccc@{}}
\toprule
Subscale & \sys $M$ ($SD$) & Baseline $M$ ($SD$) & $\Delta$ [95\% CI] & $r$ & $p$ \\
\midrule
Mental & 7.63 (4.30) & 13.63 (5.32) & $-6.00$ [$-8.83$, $-3.17$] & $-.94$ & .002 \\
Physical & 3.75 (4.01) & 5.81 (5.27) & $-2.06$ [$-3.40$, $-0.72$] & $-.84$ & .012 \\
Temporal & 7.31 (4.35) & 13.75 (4.43) & $-6.44$ [$-9.55$, $-3.32$] & $-.89$ & .003 \\
Performance & 4.44 (4.38) & 8.25 (5.98) & $-3.81$ [$-8.17$, 0.54] & $-.59$ & .074 \\
Effort & 8.06 (4.23) & 14.00 (3.92) & $-5.94$ [$-8.55$, $-3.32$] & $-.98$ & .001 \\
Frustration & 4.00 (3.81) & 9.25 (5.26) & $-5.25$ [$-8.60$, $-1.90$] & $-.85$ & .005 \\
\midrule
Raw TLX (exploratory) & 29.32 (15.39) & 53.91 (14.96) & $-24.58$ [$-35.28$, $-13.89$] & -- & $<$.001 \\
\bottomrule
\end{tabular}
\end{table}

\begin{table}[h]
\centering\footnotesize
\caption{\revise{NASA-TLX test statistics, complementing Table~\ref{tab:tlx}. Negative $r$ indicates lower workload with \sys{}. $p_{H6}$: Holm-adjusted across the six subscales (reported in the main text); $p_{H17}$: across all 17 comparisons. For Raw TLX, a Wilcoxon test agreed with the $t$-test in Table~\ref{tab:tlx} ($W = 2.0$, $p < .001$, $r = -.97$ [$-1.00$, $-.82$]).}}
\label{tab:tlx-full}
\begin{tabular}{@{}lcccccc@{}}
\toprule
Subscale & $W$ & $n$ & $r$ [95\% CI] & $p$ & $p_{H6}$ & $p_{H17}$ \\
\midrule
Mental & 3.5 & 15 & $-$.94 [$-$1.00, $-$.75] & $<$.001 & .002 & .004 \\
Physical & 7.5 & 13 & $-$.84 [$-$1.00, $-$.46] & .006 & .012 & .022 \\
Temporal & 7.5 & 16 & $-$.89 [$-$1.00, $-$.63] & $<$.001 & .003 & .007 \\
Performance & 16.0 & 12 & $-$.59 [$-$1.00, .00] & .074 & .074 & .074 \\
Effort & 1.5 & 15 & $-$.98 [$-$1.00, $-$.86] & $<$.001 & .001 & .002 \\
Frustration & 9.0 & 15 & $-$.85 [$-$1.00, $-$.52] & .002 & .005 & .010 \\
\bottomrule
\end{tabular}
\end{table}

\begin{table}[h]
\centering\footnotesize
\caption{\revise{Holm correction across all 17 comparisons: quiz score and reading time (paired $t$-tests), the six NASA-TLX subscales, and Q1--Q9 (Wilcoxon signed-rank tests). All comparisons significant within their family remain significant, and Performance remains non-significant, under both corrections.}}
\label{tab:holm17}
\begin{tabular}{@{}lcc@{}}
\toprule
Comparison & $p$ & $p_{H17}$ \\
\midrule
Quiz score & .006 & .022 \\
Reading time & .001 & .009 \\
\midrule
TLX Mental & $<$.001 & .004 \\
TLX Physical & .006 & .022 \\
TLX Temporal & $<$.001 & .007 \\
TLX Performance & .074 & .074 \\
TLX Effort & $<$.001 & .002 \\
TLX Frustration & .002 & .010 \\
\midrule
Q1 & $<$.001 & .002 \\
Q2 & $<$.001 & .002 \\
Q3 & .014 & .027 \\
Q4 & $<$.001 & $<$.001 \\
Q5 & $<$.001 & $<$.001 \\
Q6 & .001 & .010 \\
Q7 & $<$.001 & .009 \\
Q8 & .002 & .010 \\
Q9 & $<$.001 & .002 \\
\bottomrule
\end{tabular}
\end{table}

\subsubsection{Reading Time and Quiz Scores}
\label{app:readtime}
\revise{Because participants could stop whenever they felt done, we examined whether reading longer accounted for the higher scores, using a mixed model with condition, sequence, material, and reading time. The condition effect remained (19.1 points, 95\% CI [6.5, 31.7], $p = .003$), and reading time was not related to scores ($-0.53$ points per minute, 95\% CI [$-2.00$, 0.93], $p = .48$). Within each condition, reading time and quiz scores were not significantly correlated (\sys: $r = -.34$, 95\% CI [$-.72$, .19], $p = .20$; baseline: $r = -.03$, 95\% CI [$-.52$, .47], $p = .90$).}

\revise{\textit{Note.} In a second model, when each participant's change in reading time between conditions was separated from their average reading time, the condition estimate fell to 8.7 points (95\% CI [$-8.5$, 25.9], $p = .32$): within participants, reading longer tended to go with higher scores (1.98 points per minute, 95\% CI [$-1.33$, 5.29], $p = .24$), whereas participants who read longer overall tended to score lower ($-1.17$ points per minute, 95\% CI [$-2.62$, 0.27], $p = .11$). With one reading per condition for each participant, the within-participant change in reading time largely coincides with the condition, so with 16 participants the two cannot be separated.}

\subsection{Content Fidelity Audit: Procedure and Results}
\label{app:audit}
\revise{\textbf{Procedure.} The two coders read each comic page by page next to its source text and independently recorded every error with its panel, type, and severity. Each error received one type; when several applied, coders chose the first matching type in Table~\ref{tab:audit}. An error was \emph{severe} if it would lead a reader to a wrong conclusion about a rule or step, and \emph{minor} otherwise; Appendix~\ref{app:severity} gives the criteria for each type, with examples. For \sys, coders also checked each hotspot: whether it is placed on the entity it describes, and whether its linked sentences support its explanation. We then merged the two lists.}

\begin{figure}[t]
\centering
\begin{minipage}[t]{0.48\linewidth}
\centering
\includegraphics[width=\linewidth]{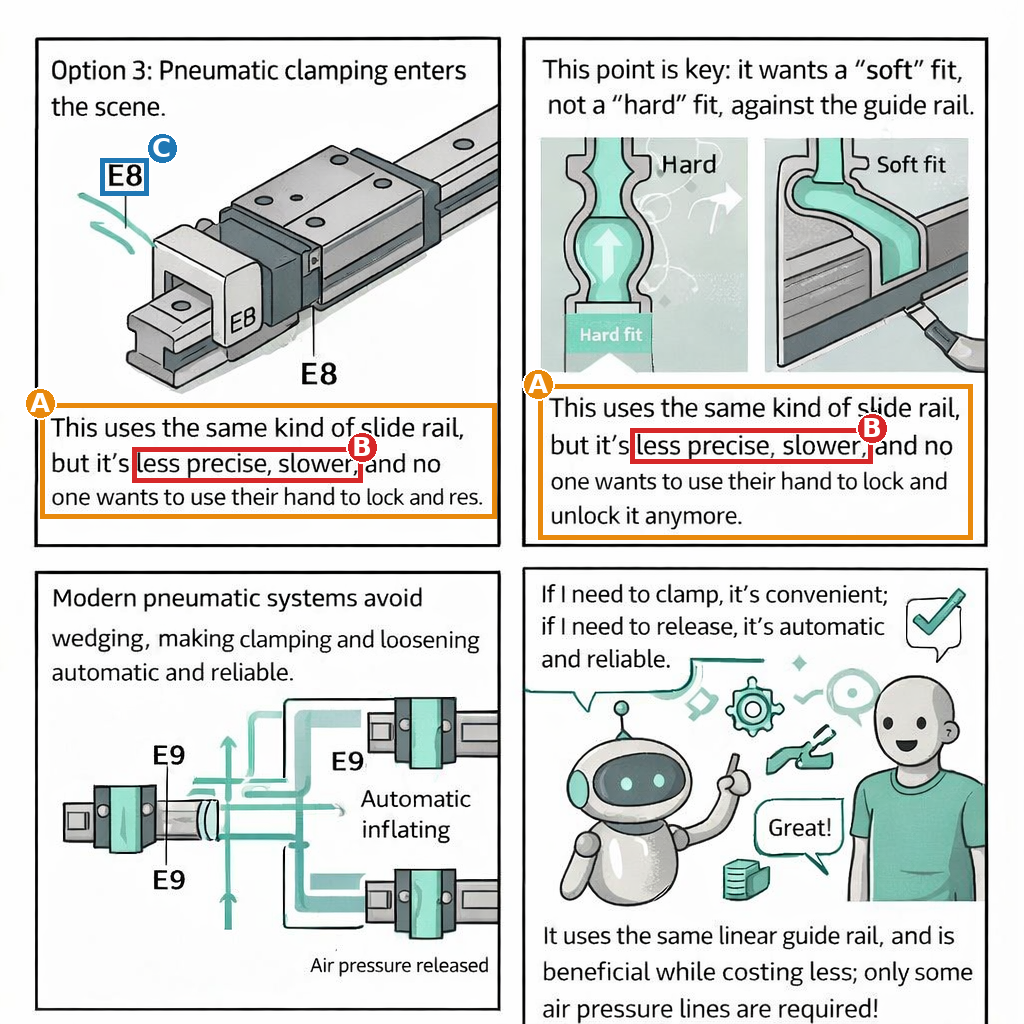}\\
\small (a) Page 5
\end{minipage}\hfill
\begin{minipage}[t]{0.48\linewidth}
\centering
\includegraphics[width=\linewidth]{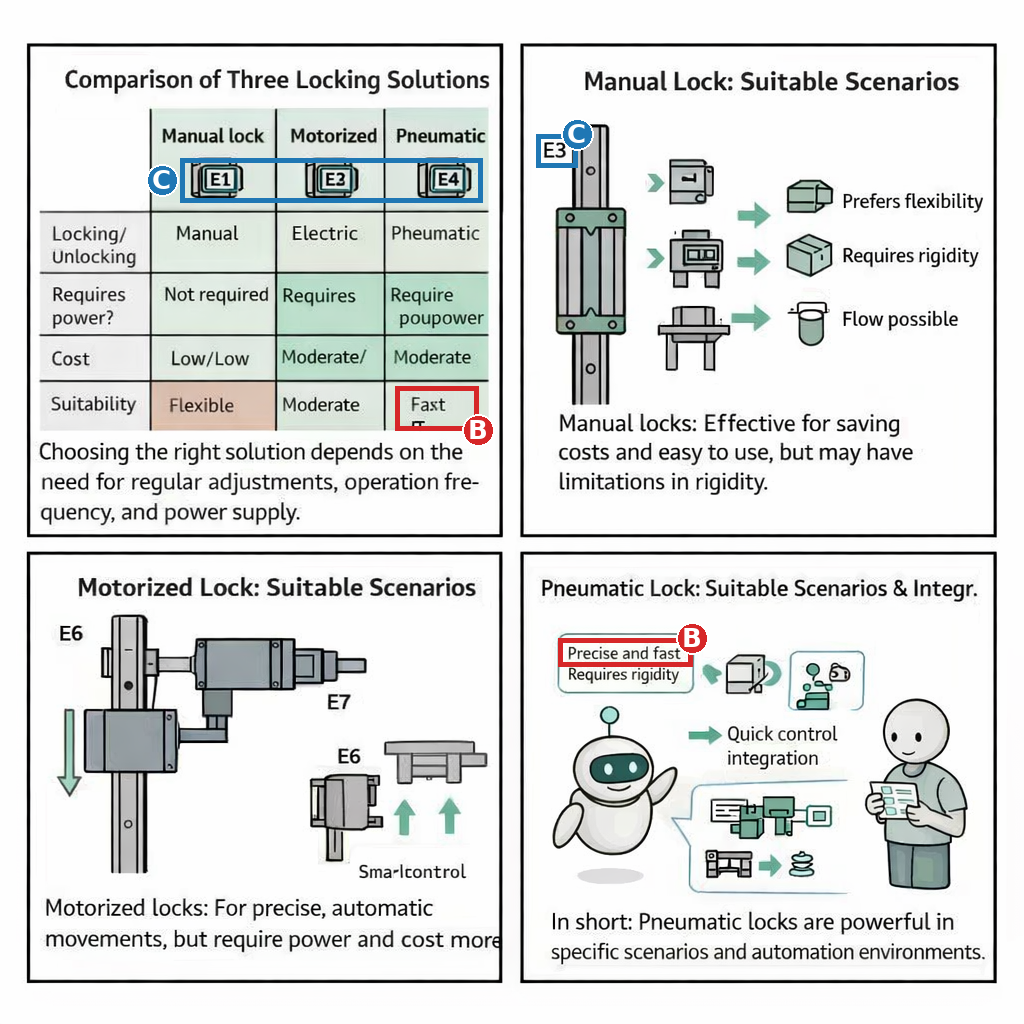}\\
\small (b) Page 6
\end{minipage}
\caption{\revise{Two pages of the mechanical-lock \sys{} comic from the expert evaluation, as generated (also in the supplementary material). (A) Two panels on page 5 repeat the same caption, so the second panel's point about a ``soft'' fit against the guide rail is not explained. (B) Page 5 calls pneumatic clamping ``less precise, slower,'' whereas page 6 labels it ``Fast'' in the comparison table and ``Precise and fast'' in the last panel. (C) Internal entity IDs are printed and do not match: the table on page 6 assigns E1, E3, and E4 to the manual, motorized, and pneumatic locks, but page 5 labels the pneumatic clamp E8, and the manual-lock panel on page 6 is labeled E3.}}
\Description{Two comic pages side by side with colored boxes. Left, page 5: four panels introducing pneumatic clamping; orange boxes labeled A mark the identical captions under the first two panels, and red boxes labeled B mark the words less precise, slower in both captions; a blue box labeled C marks the label E8 on the clamp. Right, page 6: a comparison table of manual, motorized, and pneumatic locks and three panels on their suitable scenarios; red boxes labeled B mark Fast in the table and Precise and fast in the pneumatic panel; blue boxes labeled C mark the E1, E3, and E4 icons in the table header and the E3 label in the manual-lock panel.}
\label{fig:audit-lock}
\end{figure}

\revise{\textbf{Results.} Table~\ref{tab:audit} lists the errors found. These counts should not be used to compare the conditions: the comics differ in length, and because we treated each page and the source passage it covers as one claim, an error that recurs across the pages of a comic is counted on each page where it appears. For example, on page~2 of the user-study Apache comic (\autoref{fig:system}-\icon{B}; Appendix~\ref{app:worked}), Panel~P4's speech bubble states ``By suing the author, your patent shield terminates instantly!'', which narrows Section~3's termination rule (applicable to patent litigation against any entity); this wording was introduced in the scene description written by the script-writing agent, and Validate \& Repair did not detect it because no cross-panel contradiction occurred. Similarly, in the supplementary mechanical-lock comic (\sys, pages~5--6; \revise{Figure~\ref{fig:audit-lock}}), the audit confirmed a duplicated caption across two panels and rendered-text errors alongside a cross-page contradiction describing the pneumatic lock as ``less precise, slower'' on page~5 but ``Fast'' and ``Precise and fast'' on page~6. Also, in some cases, relevant and important knowledge from the source text is not conveyed in the comic at all; it will not be identified as a claim-level error in this audit, but experts may assign it a lower information-fidelity score.}

\subsection{Content Fidelity Audit: Severity Criteria and Examples}
\label{app:severity}
\begin{figure}[h]
\centering
\begin{minipage}[t]{0.48\linewidth}
\centering
\includegraphics[width=\linewidth]{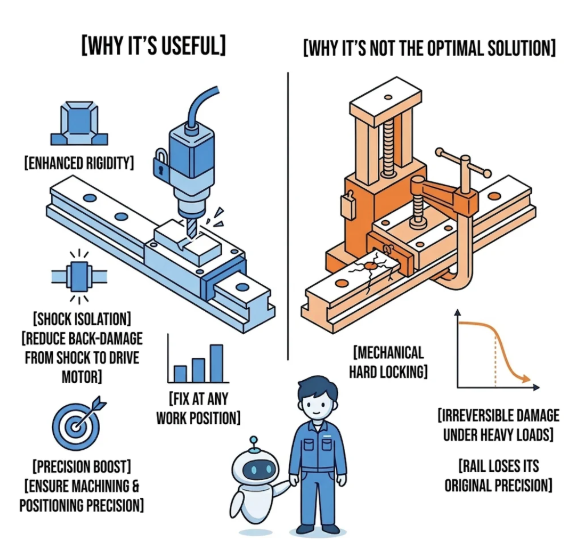}\\
\small (a) Severe
\end{minipage}\hfill
\begin{minipage}[t]{0.48\linewidth}
\centering
\includegraphics[width=\linewidth]{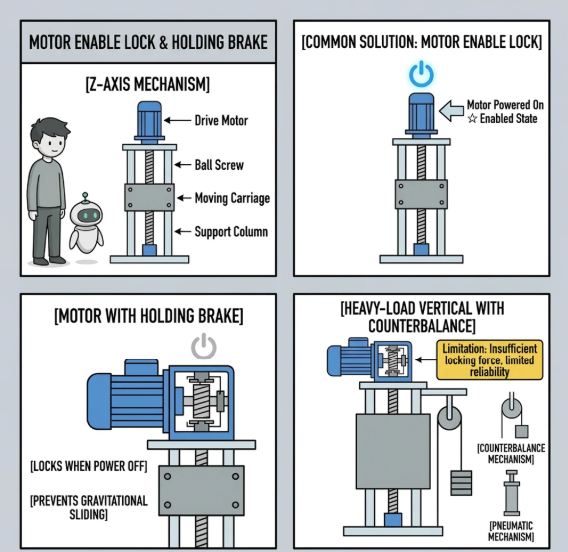}\\
\small (b) Minor
\end{minipage}
\caption{\revise{Two factual errors from the audited comics on mechanical locks. (a) Severe (Lock-17-Baseline, page 4): the page confuses a proper rail clamp with improper hard locking, so the same device is presented as useful on the left and as damaging the rail on the right; the drawn crack in the rail also contradicts basic knowledge of the material. Without an entity ledger or script-level validation in the baseline, the script-writing LLM conflated the two mechanisms on one page, and the image generator dramatized ``irreversible damage'' as a literal crack in the steel rail. (b) Minor (Lock-17-Baseline, page 6): in the first panel, the ``Ball Screw'' label points to the wrong place, at the same rod as ``Support Column''; the explanation of the motor enable lock and the holding brake is not affected. Because the image generator draws leader lines from visual appearance rather than mechanical geometry, closely adjacent shafts are easily mislabeled.}}
\Description{Two comic excerpts side by side. Left: a page titled Why it's useful and Why it's not the optimal solution, showing a blue drill on a linear guide with benefit labels, and an orange clamp labeled Mechanical hard locking that cracks the rail, with a graph of irreversible damage. Right: a four-panel page on the motor enable lock and holding brake; in the first panel, labels for Drive Motor, Ball Screw, Moving Carriage, and Support Column point to a vertical Z-axis assembly, with the Ball Screw and Support Column labels pointing to the same rod.}
\label{fig:audit-examples}
\end{figure}

\begin{figure}[h]
\centering
\begin{minipage}[t]{0.48\linewidth}
\centering
\includegraphics[width=\linewidth]{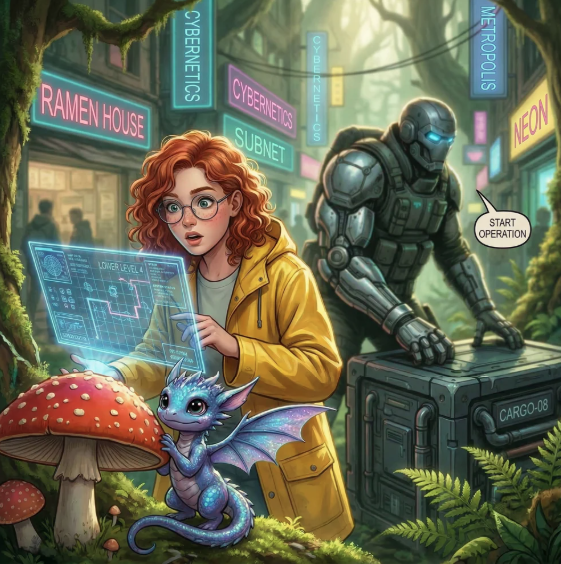}\\
\small (a) Severe
\end{minipage}\hfill
\begin{minipage}[t]{0.48\linewidth}
\centering
\includegraphics[width=\linewidth]{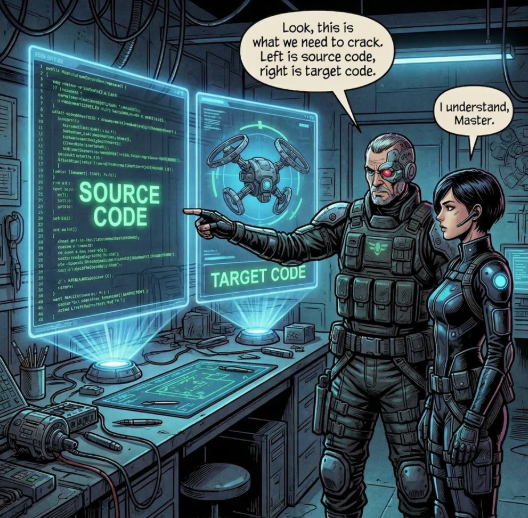}\\
\small (b) Minor
\end{minipage}
\caption{\revise{Two misleading metaphors from the audited comics. (a) Severe (Apache-03-Baseline, page 4): one concept (source code) is shown through several unrelated metaphors drawn in different styles, including a neon-lit cyberpunk street, a forest with a toadstool, a small dragon, and an armored robot at a cargo crate, so the page does not tell the reader what the image stands for. In direct prompting without a locked entity ledger or invariance constraints, the model freely mixed unrelated tropes across clauses, causing severe metaphor drift within a single scene. (b) Minor (Apache-01-Baseline, page 1): the source code is shown as code on a screen, but the target code is shown as a drone, which may lead readers to think that the two are not structurally equivalent. Without explicit rules separating literal from metaphorical mappings, the baseline kept ``source code'' literal while inventing an ad-hoc metaphor for ``target code,'' breaking structural correspondence between the two forms.}}
\Description{Two comic panels side by side. Left: a woman in a yellow raincoat holds a holographic map beside a toadstool and a small blue dragon, on a street with neon signs such as Ramen House and Cybernetics, while an armored robot leans on a crate labeled CARGO-08 and says Start operation. Right: a cyborg points at two holographic screens, one labeled Source Code showing lines of code and one labeled Target Code showing a drone, and says that the left is source code and the right is target code; a woman beside him replies that she understands.}
\label{fig:audit-metaphors}
\end{figure}

\begin{figure}[h]
\centering
\begin{minipage}[t]{0.58\linewidth}
\centering
\includegraphics[width=\linewidth]{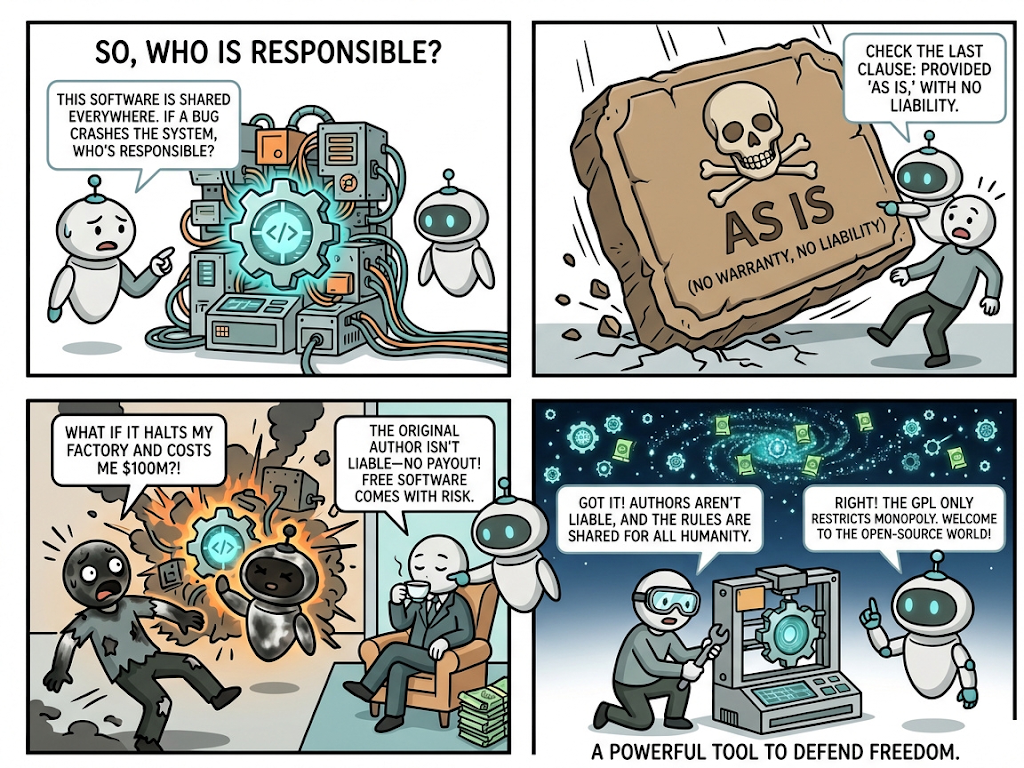}\\
\small (a) Severe
\end{minipage}\hfill
\begin{minipage}[t]{0.38\linewidth}
\centering
\includegraphics[width=\linewidth]{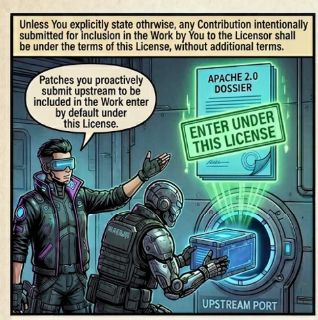}\\
\small (b) Minor
\end{minipage}
\caption{\revise{Two render errors from the audited comics. (a) Severe (ExpoComic-U2-GPL, page 4): the reader and the guide robot are merged into one character, a robot with the reader's face, so it is unclear who is using the software. Even with separate locked descriptors in the entity ledger, single-pass multi-panel image synthesis can suffer attribute leakage between co-occurring characters, and the pipeline has no post-render check to catch such blends. (b) Minor (ExpoComic-06-Apache, page 6): the caption misspells ``otherwise'' as ``othrwise''; the meaning is unaffected. Because panel text is rasterized by the image generator rather than typeset separately, dense captions remain prone to character-level misspellings.}}
\Description{Two comic excerpts side by side. Left: a four-panel page on who is responsible when GPL software fails; a robot with a human face asks the question next to the guide robot, a stone tablet labeled AS IS states that the software comes with no warranty and no liability, a factory explodes, and a reader repairs a machine. Right: one panel whose caption about contributions reads Unless You explicitly state othrwise; a man gestures toward an armored robot that places a box into a port labeled Upstream Port next to a document labeled Apache 2.0 Dossier.}
\label{fig:audit-render}
\end{figure}

\begin{figure}[h]
\centering
\begin{minipage}[t]{0.48\linewidth}
\centering
\includegraphics[width=\linewidth]{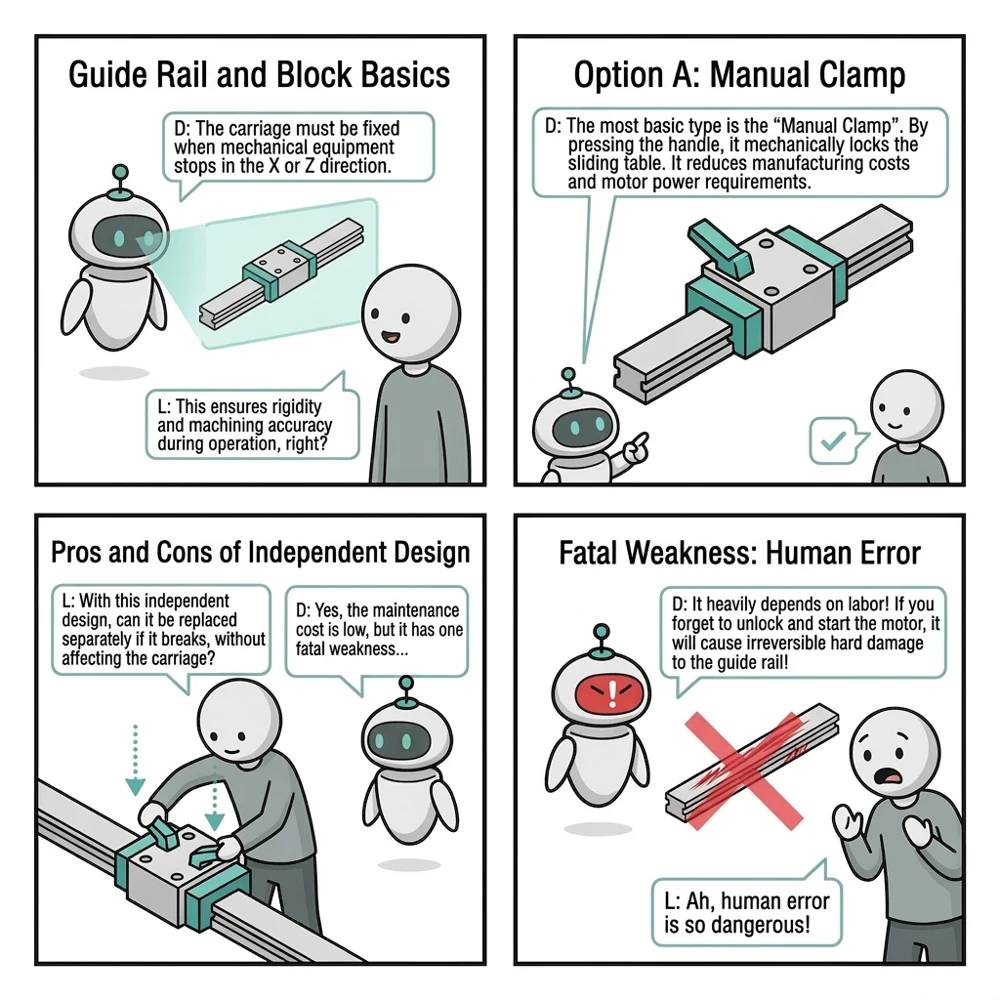}\\
\small (a) Severe
\end{minipage}\hfill
\begin{minipage}[t]{0.48\linewidth}
\centering
\includegraphics[width=\linewidth]{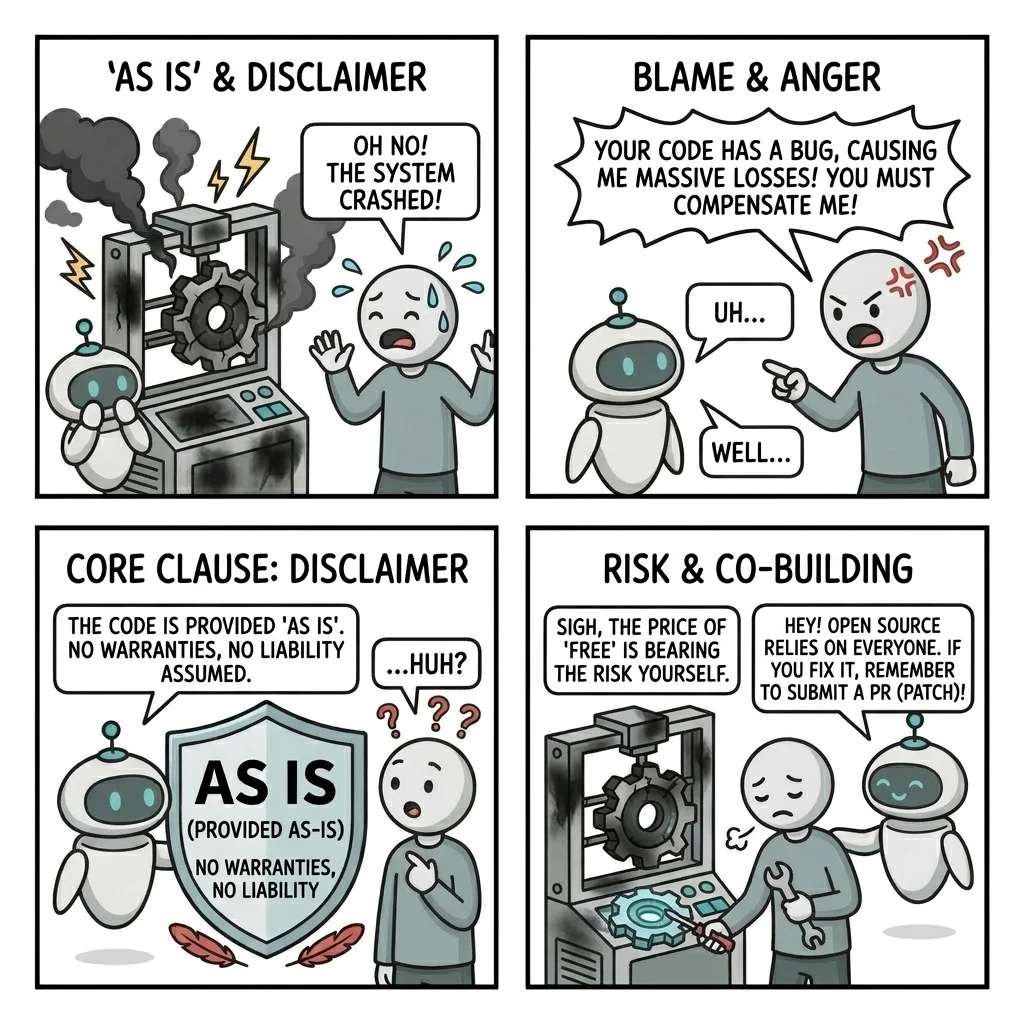}\\
\small (b) Minor
\end{minipage}
\caption{\revise{Two omitted conditions from the audited comics. (a) Severe (ExpoComic-14-Lock, page 1): the comic says the carriage must be fixed whenever the equipment stops in the X or Z direction, whereas the source allows manual clamping only after the moving part stops at the specified position; without this condition, readers may think that any stop requires locking. (b) Minor (ExpoComic-U1-Apache, page 4): the comic says the code comes with no warranties and no liability, omitting the license's exceptions for cases required by applicable law or agreed to in writing. In both cases, condensing multi-clause rules into brief speech bubbles led the script-writing agent to drop qualifying conditions, and Validate \& Repair checked that each panel cited its source sentence but not that it preserved the sentence's conditions.}}
\Description{Two four-panel comic pages side by side. Left: a robot explains guide rails and blocks to a reader; the first panel says the carriage must be fixed when the equipment stops in the X or Z direction, and later panels show a manual clamp and a rail crossed out after human error. Right: a machine breaks down, the reader angrily demands compensation, the robot holds a shield labeled As Is, no warranties, no liability, and the reader repairs the machine.}
\label{fig:audit-omission}
\end{figure}

\begin{figure}[h]
\centering
\includegraphics[width=0.48\linewidth]{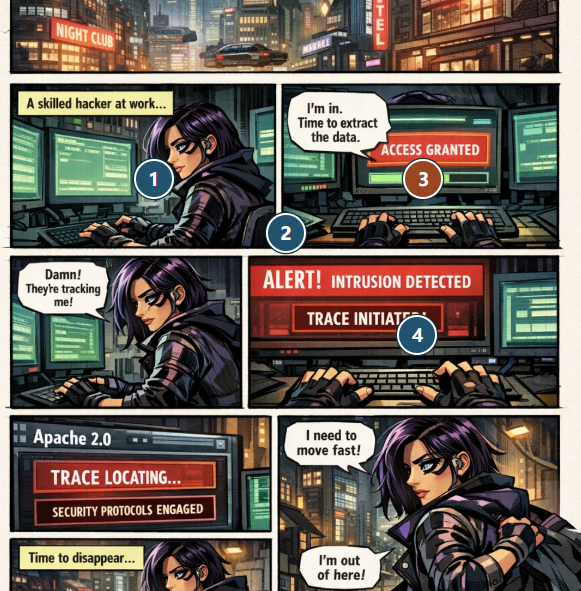}
\caption{\revise{A minor hotspot deviation (ExpoComic-12-Apache, page 5). Hotspot~2 describes the keyboard but sits slightly below it, on the border between two panels; the keyboard can still be identified. Because the Explanatory Agent predicts normalized coordinates over a multi-panel page in a single VLM pass, objects near panel borders or cropped across tight margins can shift slightly off center.}}
\Description{A cyberpunk comic page about a hacker at work, with four numbered circular hotspots. Hotspot 1 is on the hacker, hotspot 2 sits just below the keyboard on the border between two panels, hotspot 3 is on an Access Granted screen, and hotspot 4 is on a Trace Initiated alert.}
\label{fig:audit-hotspot}
\end{figure}

\revise{Table~\ref{tab:severity} gives the criteria the two coders used to rate each error and each hotspot deviation in the content fidelity audit (Section~\ref{sec:audit}) as minor or severe. In general, an error is severe if it would lead a reader to a wrong conclusion about a rule or step. Figures~\ref{fig:audit-examples}--\ref{fig:audit-omission} show two factual errors, two misleading metaphors, two render errors, and two omitted conditions from the audited comics, one of each severity. Figure~\ref{fig:audit-hotspot} shows a minor hotspot deviation; the audit found no severe ones.}

\begin{table}[h]
\centering\footnotesize
\caption{\revise{Severity criteria for each error type and for hotspot deviations in the content fidelity audit.}}
\label{tab:severity}
\begin{tabular}{@{}p{0.17\linewidth}p{0.38\linewidth}p{0.38\linewidth}@{}}
\toprule
Error type & Minor & Severe \\
\midrule
Misleading metaphor & The metaphor adds or drops a detail, or suggests a relation the source does not state, without changing when, to whom, or how the rule applies (Figure~\ref{fig:audit-metaphors}b). & The metaphor changes a condition, scope, or party of the rule, so a reader would apply the rule in the wrong cases, or one concept is shown through several inconsistent metaphors, so a reader cannot tell what the image stands for (Figure~\ref{fig:audit-metaphors}a). \\
Omitted condition & The omitted condition or exception is stated elsewhere in the comic, or leaving it out does not change when the rule applies (Figure~\ref{fig:audit-omission}b). & Without the condition or exception, the rule reads as applying more broadly or more narrowly than it does (Figure~\ref{fig:audit-omission}a). \\
Factual error (including contradictions) & The error concerns a detail that is not needed to understand the explained rule or mechanism, such as a mislabeled part (Figure~\ref{fig:audit-examples}b). & The error changes how the rule or mechanism works, or two parts of the comic give incompatible accounts of it (Figure~\ref{fig:audit-examples}a). \\
Render error & The intended text or drawing is still recognizable, as with a misspelling or a duplicated caption (Figure~\ref{fig:audit-render}b). & The text is unreadable or changes meaning, or a character or object is drawn so that a reader would misidentify it, such as two characters merged into one (Figure~\ref{fig:audit-render}a). \\
\midrule
Hotspot deviation & The hotspot is offset from the entity it describes, but the entity can still be identified and the linked sentences support the explanation (Figure~\ref{fig:audit-hotspot}). & The hotspot misses the entity entirely or links to source sentences that do not support the explanation. \\
\bottomrule
\end{tabular}
\end{table}

\subsection{Design Space Dimensions and Values}
\label{app:designspace}
\revise{Table~\ref{tab:designspace} lists, for each dimension of the design space (Section~\ref{d1}--\ref{d4}), the decisions it makes, their possible values, and where \sys records each decision.}

\begin{table*}[h]
\centering
\footnotesize
\setlength{\tabcolsep}{3pt}
\caption{\revise{Dimensions of the design space, the decisions each one makes, and their possible values. The last column gives where \sys records each decision.}}
\label{tab:designspace}
\begin{tabularx}{\textwidth}{@{}L{2.7cm} L{2.0cm} Y L{3.3cm}@{}}
\toprule
\textbf{Dimension} & \textbf{Decision} & \textbf{Values} & \textbf{In \sys} \\
\midrule
D1: Visual Style and Pedagogical Persona (Section~\ref{d1})
 & Visual style & System preset (e.g., technical blueprint, minimalist flat, vibrant cartoon); user-written style description; style of a previously generated comic & Style selection in the extension (Section~\ref{sec:interface}) \\
 & Guide persona & Generated teaching character; user-supplied guide (e.g., an organization mascot) & Character setup within the chosen style (Section~\ref{sec:interface}) \\
\midrule
D2: Structural Extraction and Logical Representation (Section~\ref{d2})
 & Entity role & \emph{Active Agent}: initiates actions, the focal subject of a panel; \emph{Passive Artifact}: acted upon or transferred; \emph{Context Stage}: the environment, a setting that stays stable across panels & \texttt{role\_type} in the entity ledger (Appendix A.4.1) \\
 & Relation type & \emph{Sequential}: make the order legible; \emph{Causal}: show the trigger and the resulting state, e.g., as a before--after pair; \emph{Definitional}: summarize in a single panel & \texttt{relation\_type} in the storyboard script (Appendix A.4.3) \\
\midrule
D3: Visual Semantics and Metaphorical Mapping (Section~\ref{d3})
 & Mapping type & \emph{Literal}: concrete referents (e.g., ``car engine''); \emph{Metonymic}: overarching categories (e.g., a gavel for ``law''); \emph{Metaphorical}: abstract mechanisms (e.g., a ``network firewall'' as a ``club bouncer''); non-literal mappings also record their structural correspondence and scope boundary & Mapping fields in the entity ledger (Appendix A.4.1--A.4.2) \\
 & Mapping direction & \emph{Forward}: from a concept to its visual; \emph{Backward}: from a visual element to its source sentences & Locked visual descriptors (forward); hotspots linked to source sentences (backward; Appendix A.4.5--A.4.6) \\
\midrule
D4: Narrative Pacing and Cognitive Chunking (Section~\ref{d4})
 & Panel granularity & \emph{Micro-level} (\texttt{Fine}): one panel per step, for short causal or sequential chains of at most $\tau_c = 3$ steps; \emph{Macro-level} (\texttt{Compressed}): one summary panel, for definitional relations or longer chains & \texttt{pacing} in the storyboard script (Appendix A.4.3, A.4.7) \\
\bottomrule
\end{tabularx}
\end{table*}

\end{document}
\endinput